\documentclass[11pt,reqno]{amsart}
\usepackage[T1]{fontenc}
\usepackage{lmodern}
\usepackage[margin=1.12in,headheight=14pt,headsep=17pt,footskip=32pt]{geometry}
\usepackage{amsmath,amssymb,mathtools,booktabs,microtype,enumitem}
\usepackage{tikz}
\usetikzlibrary{arrows.meta}
\usepackage[hidelinks,pdfencoding=auto]{hyperref}
\hypersetup{
  pdftitle={The word problem for the S combinator is decidable},
  pdfauthor={Yixuan Sun},
  pdfsubject={Decidability of conversion for finite closed S-terms (RTA Problem 97)},
  pdfkeywords={S combinator, word problem, combinatory logic, term rewriting, Bohm trees, Lean 4}
}
\setlist{topsep=4pt,itemsep=2pt,parsep=0pt,leftmargin=*}
\newtheorem{theorem}{Theorem}[section]
\newtheorem{lemma}[theorem]{Lemma}
\newtheorem{prop}[theorem]{Proposition}
\newtheorem{cor}[theorem]{Corollary}
\theoremstyle{definition}

\newcommand{\Sg}{\mathsf{S}}
\newcommand{\B}{\mathrel{\mathcal B}}
\newcommand{\E}{\mathrel{\mathcal E}}
\newcommand{\J}{\equiv}
\newcommand{\red}{\longrightarrow^{*}}
\newcommand{\hd}{\mathbin{\Downarrow}}
\newcommand{\ray}{\mathrel{\leadsto}}
\newcommand{\rays}{\mathrel{\leadsto^{*}}}
\newcommand{\rayp}{\mathrel{\leadsto^{+}}}
\newcommand{\A}{\mathcal A}
\newcommand{\F}{\mathcal F}
\newcommand{\M}{\mathcal M}
\newcommand{\C}{\mathcal C}
\newcommand{\PP}{\mathcal P}
\newcommand{\LL}{\mathcal L}
\newcommand{\Q}{\mathcal Q}
\newcommand{\yes}{\mathsf{yes}}
\newcommand{\no}{\mathsf{no}}
\newcommand{\more}{\mathsf{more}}
\newcommand{\Row}{\operatorname{Row}}
\newcommand{\Test}{\operatorname{Test}}
\newcommand{\bt}{\operatorname{BT}}
\newcommand{\Exc}{\operatorname{Exc}}
\newcommand{\apx}[1]{Appendix~\ref{#1}}
\newcommand{\sect}[1]{Section~\ref{#1}}
\newcommand{\lem}[1]{Lemma~\ref{#1}}
\newcommand{\thm}[1]{Theorem~\ref{#1}}
\newcommand{\propn}[1]{Proposition~\ref{#1}}
\newcommand{\corol}[1]{Corollary~\ref{#1}}
\allowdisplaybreaks[2]
\title[The word problem for the S combinator]{The word problem for the $\Sg$ combinator is decidable}
\author{Yixuan Sun}
\address{Kean University}
\email{sunyixua@kean.edu}
\thanks{The Lean~4 formalization is available at \url{https://github.com/Lampese/s-word-problem}.}
\date{}
\begin{document}
\begin{abstract}
We prove that conversion of finite closed terms built from the combinator $\Sg$ and binary application is decidable, answering a question of Barendregt (RTA Problem~97). Given two terms, the decision procedure determines whether they are connected by finitely many applications of the rule $\Sg xyz=(xz)(yz)$ in either direction at arbitrary positions. The algorithm aligns entire right spines by subdividing spine edges and recurses on the resulting pairs of left operands. On convertible inputs it constructs the unique least common reduct; on nonconvertible inputs it detects a disagreement at finite recursion depth, even when neither term has a head normal form. The algorithm and its correctness proof are formalized in Lean~4.
\end{abstract}
\maketitle
\section{The word problem}\label{sec:problem}

Let $\mathcal T$ be the set of finite closed terms generated by the grammar
$t ::= \Sg \mid (t\,t)$, where binary application associates to the left.
We write $|t|$ for the number of leaves of a term $t\in\mathcal T$. A single
reduction step replaces one occurrence of the left-hand side of
\begin{equation}\label{eq:rule}
               \Sg xyz \longrightarrow (xz)(yz)
\end{equation}
by its right-hand side, for $x,y,z\in\mathcal T$. Write $\red$ for zero or
more reduction steps, and write $a\J b$ (conversion) when $a$ and $b$ are
joined by a finite sequence of steps in either direction. Barendregt asked
in 1975~\cite{barendregt} whether the conversion relation $\J$ on $\mathcal T$
is decidable; this question appears as Problem~97 on the RTA List of Open
Problems~\cite{rta}.

\begin{theorem}\label{thm:main}
The algorithm in \sect{sec:test} terminates on every pair $a,b\in\mathcal T$
and returns $\yes$ if and only if $a\J b$.
\end{theorem}

By confluence, $a\J b$ holds if and only if $a$ and $b$ have a common reduct,
that is, a term $t\in\mathcal T$ satisfying $a\red t$ and $b\red t$. Indeed,
parallel reduction satisfies the diamond property: whenever one side contracts
the root redex and the other reduces its arguments in parallel, joining the
arguments inductively and substituting the common reduct of $z$ into both
copies closes the diagram, and parallel reduction has the same
reflexive--transitive closure as single-step reduction.

Enumerating reducts therefore semidecides conversion. Waldmann's decision
procedure for normalization~\cite{waldmann,combinator} already resolves every
pair in which at least one input has a normal form: if both normalize, we
compare their unique normal forms, whereas if only one normalizes, confluence
precludes conversion. The remaining difficulty is to separate nonconvertible
terms when neither normalizes, including cases in which both head reductions
diverge.

\subsection{The algorithm}\label{sec:test}
Viewing a term along its right spine, the spine of $fz$ extends that of $z$ by
a single edge from $z$ to $fz$ carrying the \emph{coefficient} $f$. The spine
comparison $\Row(a,b)$ of \sect{sec:row} either reports a conflict or outputs
a finite list of coefficient pairs $(f_1,g_1),\ldots,(f_m,g_m)$. For each
recursion depth $n\geq 0$, define $\Test_n(a,b)$ as follows:
\begin{enumerate}
\item If $a$ and $b$ are literally identical, return $\yes(a)$.
\item If $n=0$, return $\no$ when exactly one of $a,b$ is $\Sg$, and $\more$
otherwise.
\item If $n>0$, run $\Row(a,b)$. If it reports a conflict, return $\no$.
Otherwise, on output $(f_1,g_1),\ldots,(f_m,g_m)$, evaluate
$\Test_{n-1}(f_i,g_i)$ for each $1\le i\le m$. If any call returns $\no$,
return $\no$; if every call returns $\yes(t_i)$, return $\yes(v_m)$, where
$v_0=\Sg$ and $v_i=t_i v_{i-1}$; otherwise return $\more$.
\end{enumerate}
The decision procedure evaluates $\Test_n(a,b)$ for $n=1,2,\ldots$, stopping
at the first definitive answer ($\yes$ or $\no$). Here $n$ bounds the depth of
recursion into left operands, while right spines may be arbitrarily long.

\subsection{Proof strategy}
The two copies of $z$ in~\eqref{eq:rule} play asymmetric roles: the rightmost
copy preserves the suffix of the right spine already traversed, while the
left copy enters the newly created coefficient $xz$. Contracting a spine redex
therefore subdivides one spine edge into two. In \sect{sec:row}, the procedure
$\Row(a,b)$ uses decidable B\"ohm-tree equality and an invariant ray clock to
select forced subdivisions; because a single edge can admit infinitely many
subdivisions, termination of $\Row$ requires a dedicated proof (\apx{app:rows}).

Iterating $\Row$ defines a decreasing chain of decidable congruences
$R_0\supseteq R_1\supseteq\cdots$ whose intersection $\mathcal E=\bigcap_n R_n$
consists of the pairs that survive every finite recursion depth. Since a split
can produce a coefficient $xz$ larger than the original $\Sg xy$, ordinary
term size does not decrease across recursive calls. Instead, we work in the
conversion quotient $\mathcal T/{\J}$ (\sect{sec:cuts}), where right spines
induce a partial order of cuts, and trace the first unequal pair of
coefficients above a common cut back through the subdivisions that created
them (\sect{sec:origins}) along a transfinite filtration of stages indexed up
to $\omega+\omega$. A lexicographic descent (\sect{sec:descent}) rules out
any disagreement in $\mathcal E$, proving that $\mathcal E$ coincides with
conversion. On convertible inputs, the unique least common reduct supplies a
finite depth at which $\Test_n$ returns $\yes$ (\sect{sec:conclusion}).

Our analysis builds on the study of infinite $\Sg$-reductions in
\emph{Dance of the Starlings}~\cite{dance}, and the right-branch analysis,
join bounds, and Zachos terms in~\cite{preprints} motivated tracking the
surviving rightmost argument. Appendices~\ref{app:heads}--\ref{app:rows}
establish decidability of head evaluation, B\"ohm-tree equality, and row
termination; Appendices~\ref{app:bases} and~\ref{app:coverage} prove the
finiteness bounds and coverage of the filtration; and \apx{app:witness}
constructs the least common reduct and positive witness.

\section{Comparison of right spines}\label{sec:row}

\subsection{Heads and two measures}
A \emph{head} is a term of the form $\Sg$, $\Sg x$, or $\Sg xy$. Standard
leftmost head evaluation of an application $fz$ evaluates $f$ first: if $f$
reduces to $\Sg$ or $\Sg x$, it appends $z$ and stops; if $f$ evaluates to a
binary head $\Sg xy$ (written $f\hd\Sg xy$), it contracts the root and
continues with $(xz)(yz)$. We write $\bot$ when head evaluation diverges. The
\emph{B\"ohm tree} $\bt(t)$ records this head together with the B\"ohm trees
of its zero, one, or two arguments, and places a leaf $\bot$ at any divergent
subterm; we write $a\B b$ for equality of these possibly infinite trees. The
partial map $\rho$ sends a term $f\hd\Sg xy$ to its second child $y$; we write
$f\ray y$ and call the sequence of iterates of $\rho$ starting from $f$ the
\emph{ray} of $f$. Under the same hypothesis $f\hd\Sg xy$, replacing $fz$ by
$(xz)(yz)$ is called a \emph{root jump}.

\begin{prop}\label{prop:operations}
Head evaluation (including the divergent outcome $\bot$) and B\"ohm-tree
equality $\mathcal B$ are decidable, and $\mathcal B$ is a congruence
containing $\J$. Moreover, there are two computable measures:
\begin{enumerate}
\item Every term $f$ has a ray type (finite or infinite) and an integer clock
$c(f)$, both invariant under $\mathcal B$. Each ray step $f\ray y$ preserves
the ray type and decreases the clock by one.
\item For every application $fz$, the number $h(fz)$ of successive root
jumps is finite and depends only on $\bt(f)$ and $\bt(z)$. Each root jump
decreases $h$ by one.
\end{enumerate}
\end{prop}

The proofs appear in \apx{app:heads} and \apx{app:trees}. Define the
\emph{towers} $T_1=\Sg$ and $T_{h+1}=\Sg T_h$ for $h\ge 1$, and set
$G_0=\Sg T_2 T_2$, $G_{m+1}=T_2 G_m$, and $Z_{m,n}=G_m G_n$. As shown in
\apx{app:heads}, every infinite ray reaches one of the terms $Z_{m,n}$
literally, after which it evolves according to
\begin{equation}\label{eq:z}
 Z_{0,n}\hd \Sg G_{n+1}Z_{n,n+1},\qquad
 Z_{m+1,n}\hd \Sg G_n Z_{m,n}.
\end{equation}
On $Z_{m,n}$ we set $c(Z_{m,n})=m-n(n+1)/2$, and on earlier terms of an
infinite ray we add the number of steps to entry; on finite rays, $c(f)$ is
simply the number of remaining ray steps. In particular, no ray ever revisits
the same B\"ohm tree.

\subsection{A row}
\begin{figure}[htb]
\centering
\begin{tikzpicture}[y=.9cm,
  every node/.style={inner sep=2pt,text height=1.5ex,text depth=.4ex},
  branch/.style={line width=.45pt},
  spine/.style={line width=.95pt,-{Stealth[length=4.5pt,width=4pt]}},
  coefficient/.style={midway,above right,inner sep=2pt,font=\small}
]
  \node (fz) at (0,2) {$fz$};
  \node (f)  at (-1.5,0) {$f$};
  \node (z)  at (1.5,0) {$z$};
  \draw[branch] (fz) -- (f);
  \draw[spine] (z) -- node[coefficient] {$f$} (fz);

  \node[font=\small] at (2.9,1)
    {$\xrightarrow{\enspace\textstyle f\hd\Sg xy\enspace}\!{}^{*}$};

  \begin{scope}[xshift=6.7cm]
    \node (root) at (0,2) {$(xz)(yz)$};
    \node (xz) at (-1.6,1) {$xz$};
    \node (yz) at (1.6,1) {$yz$};
    \node (x)  at (-2.4,0) {$x$};
    \node (saved) at (-.8,0) {$z$};
    \node (y)  at (.8,0) {$y$};
    \node (base) at (2.4,0) {$z$};
    \draw[branch] (root) -- (xz) -- (x) (xz) -- (saved) (yz) -- (y);
    \draw[spine] (base) -- node[coefficient] {$y$} (yz);
    \draw[spine] (yz) -- node[coefficient] {$xz$} (root);
  \end{scope}
\end{tikzpicture}
\caption{Right-spine subdivision. The upward arrows carry the coefficients.}
\label{fig:split}
\end{figure}
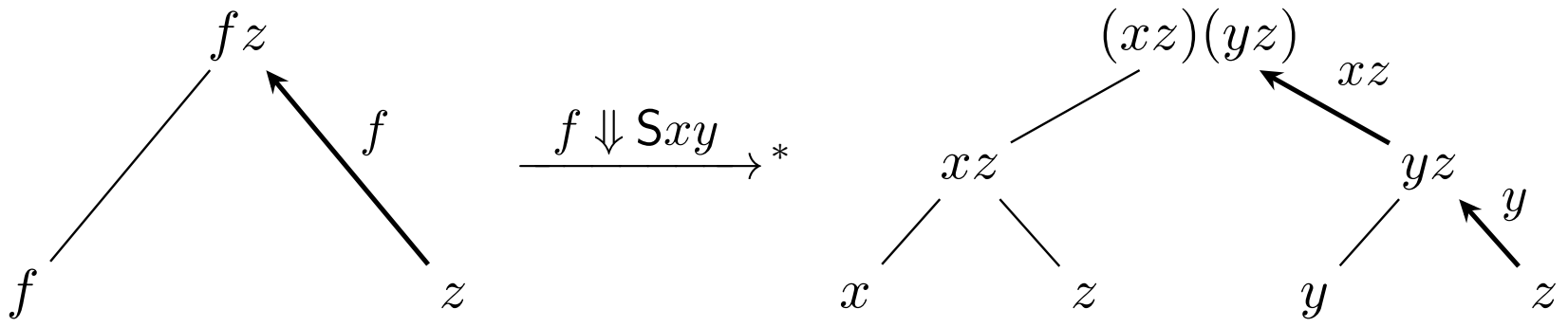

A spine edge $(f,z)$ records its coefficient $f$ and its base $z$ at creation.
We list edges from bottom to top. The initial list for $\Sg$ is empty.
For $fz$, we append $(f,z)$ to the initial list for $z$.
An edge may \emph{split} by the rule
\begin{equation}\label{eq:split}
      (f,z)\ \mapsto\ (y,z),\ (xz,yz)
      \qquad (f\hd \Sg xy).
\end{equation}
Figure~\ref{fig:split} traces the new path from $z$ through $yz$ to $(xz)(yz)$.
Further splits of the lower edge leave the copy of $z$ in the upper
coefficient $xz$ untouched.

The comparison $\Row(a,b)$ starts from the initial edge lists of $a$ and $b$
and repeats the following step. If both lists are empty, it returns the
recorded list of coefficient pairs; if only one is empty, it reports a
conflict. Otherwise, let $(f,z)$ and $(g,w)$ be the bottom edges of the two
lists:
\begin{enumerate}
\item If $f$ and $g$ have different ray types, report a conflict.
\item If $f\B g$, test whether $z\B w$; report a conflict on failure, or
record $(f,g)$, remove both bottom edges, and continue on success.
\item Otherwise, split the bottom edge on the side with the larger clock
(breaking ties to the left); if that edge has no binary head and cannot split,
report a conflict, and otherwise continue with the updated lists.
\end{enumerate}

\begin{lemma}\label{lem:rowhalts}
The loop of $\Row$ terminates on all finite lists of edges.
\end{lemma}

Termination is nontrivial because every split increases the list length by
one. In \apx{app:rows} we show that each edge admits a finite subdivision into
stable edges and two explicit classes of recurrent edges, and that comparing
recurrent edges either cancels them together or lowers a well-founded rank.

\subsection{Matching refinements}
Call a congruence $R$ \emph{admissible} if it satisfies
${\J}\subseteq R\subseteq{\mathcal B}$, reflects unary heads
($\Sg x\mathrel R\Sg a\Rightarrow x\mathrel R a$), and obeys the fork
equivalence
\begin{equation}\label{eq:fork}
 f\mathrel R g
 \quad\Longleftrightarrow\quad
 y\mathrel R b\ \text{ and }\ xz\mathrel R aw
\end{equation}
whenever $f\B g$, $z\mathrel R w$, $f\hd\Sg xy$, and $g\hd\Sg ab$. B\"ohm-tree
equality $\mathcal B$ itself is admissible by congruence and inspection of
head children.

A \emph{refinement} of an edge list is obtained by finitely many splits~\eqref{eq:split}.
Two lists \emph{match over $R$} if they admit refinements of equal length
whose corresponding coefficients and bases are pairwise related by $R$. Write
$a\mathrel{\F(R)}b$ when the initial lists of $a$ and $b$ match over $R$.
Matching over $R$ is an equivalence relation: any two refinements of the same
list share a common refinement obtained by taking the union of their split
nodes, and by~\eqref{eq:fork} any further split on one side of a match can be
mirrored on the other, proving transitivity. In particular, performing
arbitrary preliminary splits on either list does not affect matchability.

\begin{lemma}[Alignment]\label{lem:align}
Suppose $f\B g$ and $z\B w$, and let $(f,z)$ and $(g,w)$ be refined
separately. If the resulting lists match entry by entry over $R$ from the
bottom up to the length of the shorter list, then they have equal length and
satisfy $f\mathrel R g$ and $z\mathrel R w$. The same holds when reading from
the top down.
\end{lemma}
\begin{proof}
We induct on the total number of splits. If exactly one edge is split, its
bottom coefficient is a proper ray descendant with a strictly smaller clock,
whereas its top edge has undergone at least one root jump and therefore has a
strictly smaller $h$-value; thus matching from either end rules out a
one-sided split. If both edges are split, their corresponding lower and upper
children have tree-equal coefficients and bases. Applying the induction
hypothesis in reading order forces the first child pair to end simultaneously,
after which the induction hypothesis applies to the second child pair.
Equation~\eqref{eq:fork} then recovers $f\mathrel R g$, while the lower
children recover $z\mathrel R w$. The base case of two unsplit edges is
immediate.
\end{proof}

\begin{prop}\label{prop:next}
For every admissible congruence $R$, the relation $\F(R)$ is admissible and
contained in $R$. Whenever $f\B g$ and $z\B w$, we have
\begin{equation}\label{eq:factor}
 fz\mathrel{\F(R)}gw\quad\Longleftrightarrow\quad
 f\mathrel R g\ \text{ and }\ z\mathrel{\F(R)}w .
\end{equation}
\end{prop}
\begin{proof}
Multiplying the coefficients of any refinement onto $\Sg$ recovers the
original term modulo $R$ by~\eqref{eq:split}, which gives
$\F(R)\subseteq R$. Appending a pair of $R$-related coefficients preserves a
match of bases, so $\F(R)$ is a congruence, and a single split realizes the
rule~\eqref{eq:rule}. Top alignment at the last edge yields the forward
direction of~\eqref{eq:factor}, while the reverse direction is immediate.

Setting $f=g=\Sg$ in~\eqref{eq:factor} gives injectivity of $x\mapsto\Sg x$
modulo $\F(R)$, since $\F(R)\subseteq\mathcal B$. Under the hypotheses
of~\eqref{eq:fork}, applying~\eqref{eq:factor} to the two heads $f\hd\Sg xy$
and $g\hd\Sg ab$ yields
\[
 f\mathrel{\F(R)}g\quad\Longleftrightarrow\quad
 x\mathrel R a\ \text{ and }\ y\mathrel{\F(R)}b .
\]
When $z\mathrel{\F(R)}w$, a second application of~\eqref{eq:factor} replaces
$x\mathrel R a$ by $xz\mathrel{\F(R)}aw$, establishing~\eqref{eq:fork} for
$\F(R)$.
\end{proof}

\begin{lemma}\label{lem:tests}
For every admissible congruence $R$, we have $a\mathrel{\F(R)}b$ if and only
if $\Row(a,b)$ succeeds without conflict and every recorded coefficient pair
belongs to $R$.
\end{lemma}
\begin{proof}
We maintain the invariant that, whenever all previously recorded pairs belong
to $R$, the bases of the current bottom edges (if both lists are nonempty) are
related by $R$; this holds initially at $\Sg$ and is preserved by both splits
and recorded matches. In any matching refinement, the bottom coefficients must
lie on the rays of $f$ and $g$, so their ray types must coincide. When
$f\B g$, bottom alignment (\lem{lem:align}) forces the bottom pair $(f,g)$ to
match and reduces the task to matching the remaining tails. When $f\not\B g$
and $c(f)\geq c(g)$, no term on the ray of $g$ can have the same B\"ohm tree
as $f$, so every matching refinement must split the left edge; the case
$c(f)<c(g)$ is symmetric. This justifies every case of the loop (including
empty lists), and \lem{lem:rowhalts} completes the induction.
\end{proof}

Now define the decreasing sequence of congruences
\begin{equation}\label{eq:levels}
 R_0=\mathcal B,\qquad R_{n+1}=\F(R_n),\qquad
 \mathcal E=\bigcap_{n\geq0} R_n .
\end{equation}
Each $R_n$ contains conversion and is decidable by \propn{prop:operations} and
\lem{lem:tests}. Their intersection $\mathcal E$ is again admissible, and
because the pair list produced by $\Row(a,b)$ is independent of $R$,
\lem{lem:tests} yields the fixed-point identity
\begin{equation}\label{eq:fixed}
                         \mathcal E=\F(\mathcal E).
\end{equation}
Finally, for every $n\geq 1$, $\Test_n(a,b)$ avoids returning $\no$ if and
only if $a\mathrel{R_n}b$: at depth $0$, every pair produced by $\Row$ already
satisfies $f_i\B g_i$ and thus avoids $\no$, and induction on $n$ follows from
\lem{lem:tests} (with literal identity accepted at all depths).

\section{Cuts in a right spine}\label{sec:cuts}

We now work in the conversion quotient $\mathcal T/{\J}$, writing $=$ for
equality modulo $\J$. Every congruence containing $\J$ descends to this
quotient, so our remaining goal is to prove that $P\E Q$ implies $P=Q$. By
confluence and backward head evaluation (\apx{app:heads}), heads and their
children are well-defined in $\mathcal T/{\J}$.

Write $X\le T$ if $T$ is obtained from $X$ by finitely many (possibly zero)
left multiplications. A \emph{path} from $X$ to $T$ is such a sequence of left
multiplications, and its intermediate terms are \emph{cuts}. Denote the
downward set of cuts of $T$ by $\downarrow T=\{X:X\le T\}$.

\begin{lemma}\label{lem:cuts}
The relation $\le$ is a partial order with least element $\Sg$, each
$\downarrow T$ is linearly ordered, and $X<fX$ holds for all $f,X$. Any
finite set of cuts inside an interval can be exposed by refining any path
across that interval, and any finite family of paths across the same interval
admits a common refinement.
\end{lemma}
\begin{proof}
A nonempty path from $X$ to itself would yield two convertible
representatives, one extending the other's right spine by nonempty edges.
Since ${\J}\subseteq R_1$, their initial lists match over $\mathcal B$; bottom
alignment cancels the common spine and leaves a nonempty list matched against
the empty list, a contradiction. This proves strictness ($X<fX$) and
antisymmetry.

Given finitely many paths to the same endpoint, prefix each by a path from
$\Sg$ and choose literal representatives realizing them. By confluence, these
representatives have a common reduct at the top. A reduction inside a left
operand leaves the quotient edge list unchanged, whereas a contraction along
the right spine splits one edge as in~\eqref{eq:split} while retaining its old
base in the rightmost copy. Thus the right spine of the common reduct refines
every given path, and by strictness any two occurrences of the same cut
coincide. Comparability within $\downarrow T$ and both refinement claims
follow immediately.
\end{proof}

A \emph{stable} edge, whose coefficient has no binary head, contains no
interior cut. In particular, $\Sg c$ is an immediate successor of $c$, and
$\Sg ab$ is an immediate successor of $b$, so a finite ray segment visits
every cut between its endpoints; each ray step $f\ray g$ gives $gz<fz$. The
splitting rule yields two further facts:
\begin{enumerate}
\item If $z<r\le fz$, there exists $p$ with $f\rays p$ and $pz\le r$; when
$r<fz$, there also exist $z\le v<r$ and $d$ with $(dv)r\le fz$. (Take the
bottom edge of a refinement exposing $r$, together with the upper child of the
split that first exposes $r$.)
\item If $az$ and $bz$ share an upper bound, then $a$ and $b$ have a common
ray descendant, visible immediately above $z$ in a common refinement. The same
conclusion holds whenever $az$ and $bz$ share any cut strictly above $z$, by
applying item~1 to that cut on both sides. If in addition $a\le b$, then
$b\rays a$ and $az\le bz$, since the common ray descendant lies at or below
$a$.
\end{enumerate}

\begin{lemma}[Transfer]\label{lem:transfer}
Whenever $P\E Q$, the chains $\downarrow P$ and $\downarrow Q$ are in
order-preserving bijection matching cuts related by $\mathcal E$, and any
prescribed finite paths on either side can be retained by refinement. If
$P\ne Q$, there exists a first unequal pair of coefficients
\begin{equation}\label{eq:clash}
        L\E L',\qquad L\ne L',\qquad LW\le P,\qquad L'W\le Q
\end{equation}
over a common base $W$; given any common cut $X$ of $P$ and $Q$, one may
choose $W\ge X$.
\end{lemma}
\begin{proof}
Restricted to a single chain $\downarrow T$, the relation $\mathcal E$
coincides with equality by the common-prefix argument of \lem{lem:cuts} (which
used only $R_1$). Choose literal representatives realizing the prescribed
paths via \lem{lem:cuts}; by~\eqref{eq:fixed}, their refinements match over
$\mathcal E$. Paired vertices are $\mathcal E$-related by congruence, each
partner is unique by equality on a chain, and pairing any two cuts
simultaneously shows that the bijection preserves order. By bottom alignment,
identical paths up to a common cut $X$ can be paired first. If $P\ne Q$, at
least one subsequent coefficient pair must differ; choosing the first such
pair yields~\eqref{eq:clash} with identical earlier edges and hence a common
base $W\ge X$.
\end{proof}

In particular, suppose $z<P\le az$, $z<Q'\le Q$, $Q'\le bz$, and $P\E Q$.
Retaining the cuts at $z$ and $Q'$ yields ray descendants $a\rays p$ and
$b\rays q$ with $p\E q$ immediately above $z$; if $a\le b$, then $p,q\le b$
lie on one chain, forcing $p=q$ and hence $az\le bz$.

\begin{lemma}\label{lem:cone}
For every $W$, the relation $\mathcal E$ coincides with equality on the cone
\[
  \C(W)=\downarrow W\ \cup\!
               \bigcup_{d\le c,\;cz\le W}\downarrow(dz).
\]
\end{lemma}
\begin{proof}
Let $P,Q\in\C(W)$ satisfy $P\E Q$. If both lie in $\downarrow W$ they agree,
so assume $P\not\le W$ and pick $z<P\le dz$ with $d\le c$ and $cz\le W$. No
cut $r>z$ can lie below both $Q$ and $W$: otherwise applying the remark above
with $Q'=\min(r,cz)$ would force $dz\le cz\le W$. In particular $Q\not\le W$
(else $Q\le z<P$), so we may write $w<Q\le aw$ with $a\le b$ and $bw\le W$.
Comparing $z$ and $w$ inside $\downarrow W$ and applying the exclusion on each
side yields $z=w$. Since $cz,bz\le W$, the rays of $c$ and $b$ meet at some
$h$. We cannot have $h\le d$ (which would imply $c\rays d$ and $P\le cz\le W$)
or $h\le a$, so $d,a<h$ are comparable; the same remark then makes $dz$ and
$az$ comparable, placing $P$ and $Q$ on a single chain where they must agree.
\end{proof}

\subsection{Two kinds of base}
Recall from \sect{sec:row} that the \emph{towers} are $T_1=\Sg$ and
$T_{h+1}=\Sg T_h$ ($h\ge 1$); a term is \emph{wide} if it is not a tower. Let
$\LL$ be the smallest class containing $\Sg$ and closed under
$t\mapsto \Sg T_h t$ for all $h\geq 1$. Members of $\LL$ are called
\emph{light}, and all other terms are \emph{heavy}. Every light term has a
normal representative and only finitely many cuts, all of them light; hence
heaviness is upward closed. Call a term $f$ \emph{cold} if its ray never
reaches $\Sg$. Coldness is also upward closed (a ray reaching $\Sg$ exhausts
the chain below its starting point), and every cold term is heavy.

Call a binary head $\Sg ab$ \emph{ordered} if $a\le b$ and \emph{unordered}
otherwise. Write $p\preccurlyeq f$ if $p$ can be reached from $f$ by finitely
many (possibly zero) \emph{allowed moves} of the two kinds
\begin{equation}\label{eq:allowed}
          \Sg ab\mapsto b,\qquad
          \Sg ab\mapsto a\quad\text{when }a\le b .
\end{equation}
Clearly $p\preccurlyeq f$ implies $p\le f$. Let $\Q$ denote the set of terms
from which allowed moves reach neither a unary head nor an unordered binary
head.

\begin{prop}\label{prop:finite}
For every heavy $X$ and arbitrary $p$,
\begin{equation}\label{eq:heavy}
 \Sg c\preccurlyeq pX\ \Longrightarrow\ c\le X,\qquad
 \Sg ab\le pX,\ X<b\ \Longrightarrow\ a<b .
\end{equation}
When $X$ is cold, the first implication also holds with $\le$ in place of
$\preccurlyeq$. Moreover, for all $T$ and $Y$, the two sets
\[
 \{\Sg c:\Sg c\le T\},\qquad
 \A(Y)=\{z<Y:\exists h,\ Y\le hz\}
\]
are finite. We write $u(T)$ for the cardinality of the first set.
\end{prop}
The proof in \apx{app:bases} relies on the finite row subdivision of
\apx{app:rows}. The set $\A(Y)$ collects all bases from which a single left
multiplication can reach or pass $Y$, providing the finiteness needed when
comparing histories with distinct initial bases.

Define a restricted enlargement of $\downarrow W$ by
\begin{equation}\label{eq:lambda}
 \Lambda(W)=\downarrow W\ \cup\!
 \bigcup_{\substack{d\le c,\;cz\le W,\;z\in\LL\\
                  (z,dz]\cap\LL=\varnothing}}\downarrow(dz).
\end{equation}
Clearly $\Lambda(W)$ is downward closed, monotone in $W$, and contained in
$\C(W)$.

\begin{lemma}\label{lem:lambda}
If $T\in\Lambda(W)$, then $\Lambda(T)\subseteq\Lambda(W)$. If moreover
$T\not\le W$, then $T$ and $W$ share no heavy cut. In particular, for any cold
term $a\in\Lambda(b)\setminus\downarrow b$, the conditions
\begin{equation}\label{eq:cold}
 X<P\le aX,\qquad X<Q\le bX,\qquad P\E Q
\end{equation}
cannot hold simultaneously.
\end{lemma}
\begin{proof}
Suppose $T\in\Lambda(W)\setminus\downarrow W$, witnessed by $z<T\le dz$ with
$d\le c$, $cz\le W$, $z\in\LL$, and $(z,dz]\cap\LL=\varnothing$. Consider any
further addition $ey$ to $\Lambda(T)$ with $e\le g$, $gy\le T$, and $y\in\LL$.
Since $(z,dz]$ contains no light terms, $y\le z$. If $gy\le z$, then $ey$ is
already included in $\Lambda(W)$. If $y<z<gy$, pick $g\rays h$ with $hy\le z$:
when $h\le e$ we get $ey\le gy\le T\in\Lambda(W)$, and when $e\le h$ the bound
$hy\le z\le W$ places $ey$ in $\Lambda(W)$. If $y=z$, let $h$ be a common ray
descendant of $g$ and $d$: again $h\le e$ gives $ey\le T$, while $e\le h\le d\le c$
places $ey$ in $\Lambda(W)$.

If $T$ and $W$ shared a heavy cut $U$, we would have $U>z$, and
$\min(U,cz)$ would be a common cut of $dz$ and $cz$ strictly above $z$,
forcing $dz\le cz\le W$, a contradiction. Finally,~\eqref{eq:cold} would yield
$\mathcal E$-related ray descendants of $a$ and $b$; both lie in $\Lambda(b)$
and therefore coincide by \lem{lem:cone}, producing a common cold (hence heavy)
cut of $a$ and $b$.
\end{proof}

\section{Origins of coefficients and synchronized histories}\label{sec:origins}

When a spine comparison produces a clash~\eqref{eq:clash}, recursing on $L$
and $L'$ can enlarge both trees. Instead of inducting on term size, we trace
each coefficient back to the edge that generated it along a transfinite
filtration of the quotient $\mathcal T/{\J}$.

\subsection{The filtration}
We index the filtration stages by the ordinals $r<\omega+\omega$, that is,
$0,1,\ldots,\omega,\omega+1,\ldots$, forming two consecutive copies of the
natural numbers. Intuitively, the first limit stage $D_\omega$ already
contains all normal forms, towers, and chains, and is closed under heavy right
operands; the two transfinite successor stages $\omega+1$ and $\omega+2$
adjoin the two infinite-tree presentation families (chain products and
$Z_{m,n}\Sg$) applied to light arguments, after which $D=\bigcup_{r<\omega+\omega}D_r$
covers all of $\mathcal T/{\J}$ (\apx{app:coverage}).

At any successor stage $r=s+1$, call the elements of $D_s$ \emph{small}
relative to $r$. A \emph{starting edge} at stage $r$ is a pair $(f,X)$ with
heavy base $X\in D_r$ whose coefficient $f$ is either small or lies in
$\Lambda(X)\cap D_r$ and satisfies
\begin{equation}\label{eq:unary}
 \Sg c\preccurlyeq f\quad\Longrightarrow\quad
 c\le X\ \text{ or }\ c\in D_s\ \text{ or }\
 c\in\Lambda(X)\cap\Q\text{ is cold}.
\end{equation}
In particular, every $f\le X$ forms a starting edge with $X$.

A \emph{history} from $(f,X)$ of length $k\ge 0$ is a finite sequence
\begin{equation}\label{eq:history}
 \begin{aligned}
 Z_0&=X,& F_0&=f,\\
 Z_{j+1}&=B_j Z_j,& F_{j+1}&=A_j Z_j
       &&(\Sg A_j B_j\preccurlyeq F_j,\ 0\le j<k),
 \end{aligned}
\end{equation}
producing the edges $(L,W)$ with $W=Z_k$ and $L\preccurlyeq F_k$. Under the
splitting rule~\eqref{eq:split}, a lower split adjusts the final choice
$L\preccurlyeq F_k$, whereas an upper split extends the history by one step.

\begin{prop}[Filtration]\label{prop:rank}
There exists an increasing family of sets $(D_r)_{r<\omega+\omega}$ covering
$\mathcal T/{\J}$, with $D_0=\{\Sg\}$ and $D_\omega=\bigcup_{n<\omega}D_n$,
such that every $D_r$ is downward closed and closed under taking head
children, and every successor stage $r=s+1$ satisfies:
\begin{enumerate}
\item Every $T\in D_r$ admits a path from $\Sg$ on which, after arbitrary
further refinement, each edge either has a small coefficient or arises from a
starting edge at $r$ via a history.
\item Every history from a starting edge at $r$ remains inside $D_r$ (its
coefficients, bases, and products all lie in $D_r$). Moreover, for every
unordered head $\Sg ab\preccurlyeq F_j$, the pair $(a,Z_j)$ is a starting edge
at $r$, and either $a,b$ are both small or $b\in\Lambda(Z_j)$.
\item For every unordered binary head $\Sg ab\le T\in D_r$,
\begin{equation}\label{eq:unordered}
             a\in D_s\quad\text{or}\quad
             a\in\Lambda(b)\cap D_r\cap\Q\text{ is cold}.
\end{equation}
\end{enumerate}
\end{prop}

Associated to this filtration is the lexicographic measure
\[
  \lambda(f)=\bigl(\min\{r:f\in D_r\},\
                  {\bf1}_{f\notin\Q},\ u(f)\bigr),
\]
whose first coordinate is never $\omega$ (since $D_\omega=\bigcup_{n<\omega}D_n$).
Downward closure, closure of $\Q$ under allowed moves, and~\eqref{eq:unordered}
yield the descent inequalities
\begin{equation}\label{eq:drop}
\begin{aligned}
 p\preccurlyeq f &\ \Longrightarrow\ \lambda(p)\le\lambda(f),\\
 \Sg c\preccurlyeq f &\ \Longrightarrow\ \lambda(c)<\lambda(f),\\
 \Sg ab\preccurlyeq f,\ a\not\le b
       &\ \Longrightarrow\ \lambda(a)<\lambda(f).
\end{aligned}
\end{equation}
Indeed, a unary head forces $f\notin\Q$ and $u(c)<u(f)$, while an unordered
head forces $f\notin\Q$ and lowers either the first or the second coordinate
at the minimal stage containing $f$.

\subsection{Intervals described by histories}
For any heavy $X$ and arbitrary $f$, let $\M_X(f)$ denote the union of all
intervals $[X,LW]$ over all histories from $(f,X)$ and all final choices
$L\preccurlyeq F_k$. In particular, $[X,fX]\subseteq\M_X(f)$.

\begin{lemma}\label{lem:origin}
Every $T\in\M_X(f)$ admits a path from $X$ whose edges, under any refinement,
all arise from histories starting at $(f,X)$. Whenever $\Sg ab\le T$ with
$b>X$, we have $a<b$. If the final step of a nonempty history is ordered, then
$L\in\C(W)$, and $L\ge X$ implies $L\in\M_X(f)$.
\end{lemma}
\begin{proof}
Follow the edges $(B_j,Z_j)$ in order, append $(L,W)$, and expose $T$; the
splitting behavior noted after~\eqref{eq:history} preserves history origins.
For the second assertion, assume first that $\Sg ab\le LZ_k$. If $b>Z_k$,
then~\eqref{eq:heavy} gives $a<b$. If $b=Z_k>X$, the coefficient immediately
above $b$ gives $L\rays\Sg a$, so $\Sg a\preccurlyeq A_{k-1}Z_{k-1}$ and
hence $a\le Z_{k-1}<b$ by~\eqref{eq:heavy}. If $b<Z_k$, then $\Sg ab\le Z_k$
and we repeat on the preceding step. Finally, if $A_{k-1}\le B_{k-1}$, then
$L\le A_{k-1}Z_{k-1}$ and $W=B_{k-1}Z_{k-1}$ immediately place $L\in\C(W)$,
and $A_{k-1}\preccurlyeq F_{k-1}$ makes $L\in\M_X(f)$ whenever $L\ge X$.
\end{proof}

\subsection{An unordered last step}
For a nonempty history~\eqref{eq:history}, abbreviate $V=Z_{k-1}$,
$a=A_{k-1}$, and $b=B_{k-1}$, so that
\begin{equation}\label{eq:last}
                W=bV,\qquad L\le aV .
\end{equation}
When $k=1$ and the sole step is unordered, we have $V=X$ and
$\lambda(a)<\lambda(f)$ by~\eqref{eq:drop}. Longer histories ending in an
unordered choice are rigidly constrained.

\begin{lemma}\label{lem:tail}
If a history of length $k\ge 2$ ends with an unordered choice $a\not\le b$,
then there exists a sequence of consecutive final bases $U_1,\ldots,U_l$
($l\ge 2$) satisfying
\begin{equation}\label{eq:tail}
 U_0=B\le X<U_1,\qquad U_{j+1}=U_{j-1}U_j\quad(1\le j<l),
 \qquad U_l=W,
\end{equation}
with $U_{l-2}=b$, such that the choice producing $U_2$ is an unordered head
$\Sg AB$. Moreover, if $B<X$, then $\Sg AB\le X$.
\end{lemma}
\begin{proof}
Work backwards from an unordered choice $\Sg A_j B_j\preccurlyeq F_j$ at index
$j\ge 1$. Because $F_j=A_{j-1}Z_{j-1}$,~\eqref{eq:heavy} yields
$B_j\le Z_{j-1}$. The strict inequality $X<B_j<Z_{j-1}$ is impossible, as
adjacency would place $\Sg A_j B_j\le Z_{j-1}$, contradicting \lem{lem:origin}.
If $B_j\le X$, we stop with $U_1=Z_j$ (and when $B_j<X$, adjacency with
$X\le F_j$ gives $\Sg A_j B_j\le X$). Otherwise $B_j=Z_{j-1}>X$; the edge just
above $Z_{j-1}$ then gives $A_{j-1}\rays\Sg A_j$. An ordered previous choice
would imply $\Sg A_j\preccurlyeq F_{j-1}=A_{j-2}Z_{j-2}$ and hence
$A_j\le Z_{j-2}<B_j$, contradicting unorderedness. Thus the preceding choice
is unordered as well, and iterating backward yields~\eqref{eq:tail}.
\end{proof}

\begin{figure}[htb]
\centering
\begin{tikzpicture}[
  every node/.style={inner sep=2.5pt},
  history prefix/.style={dashed,thin,-{Stealth[length=4pt,width=3.5pt]}},
  forced step/.style={line width=.8pt,-{Stealth[length=4.5pt,width=4pt]}},
  second child/.style={midway,above,font=\small}
]
  \node (X) at (0,.39) {$X$};
  \node (Xp) at (0,-.39) {$X'$};
  \node (U1) at (2,0) {$U_1$};
  \node (U2) at (4.55,0) {$U_2$};
  \node (U3) at (6.6,0) {$U_3$};
  \node at (7.85,0) {$\cdots$};
  \node (V) at (9.2,0) {$U_{l-1}$};
  \node (W) at (12.55,0) {$U_l=W$};
  \draw[history prefix] (X) to[out=0,in=155] (U1);
  \draw[history prefix] (Xp) to[out=0,in=205] (U1);
  \draw[forced step] (U1) -- node[second child] {$U_0=B$} (U2);
  \draw[forced step] (U2) -- node[second child] {$U_1$} (U3);
  \draw[forced step] (V) -- node[second child] {$U_{l-2}=b$} (W);
\end{tikzpicture}
\caption{Synchronization of histories. Solid arrows join consecutive bases.}
\label{fig:sync}
\end{figure}
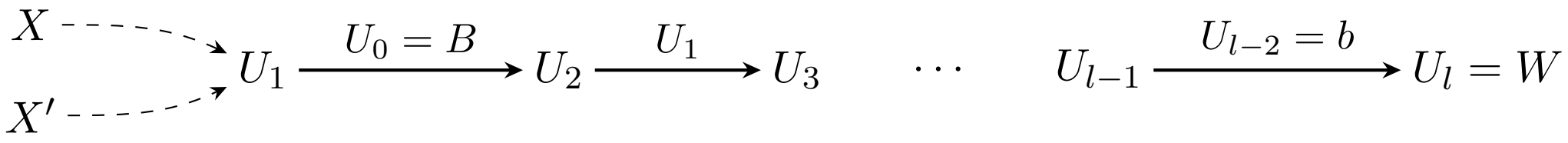

\begin{lemma}[Synchronization]\label{lem:sync}
Every history from a base $X'$ with $B\le X'<U_1$ to $U_l$ visits
$U_1,\ldots,U_l$ consecutively. At $U_j$ it selects $U_{j-1}$ as the second
child for $1\le j<l$ (Figure~\ref{fig:sync}).
\end{lemma}

\begin{proof}
No single application can satisfy $B\le z<U_j<Hz\le U_l$ for $1\le j<l$.
Indeed, choose $m$ with $U_{m-1}\le z<U_m\le U_j$; cutting at $U_m$ yields
$(pv)U_m\le Hz$ with $z\le v<U_m$, so $pv>U_{m-1}$. Since both $(pv)U_m$ and
$U_{m-1}U_m=U_{m+1}$ lie below $U_l$, their coefficients share a ray
descendant, forcing $pv\rayp U_{m-1}$. The final step from some
$\Sg cU_{m-1}$ gives
\[
            (cU_m)U_{m+1}\le(pv)U_m\le Hz,\qquad cU_m>U_m .
\]
Iterating this step pushes $Hz$ strictly above $U_l$, a contradiction. The
history must therefore visit every $U_j$ ($1\le j\le l$).

At $U_j$, suppose inductively that the current coefficient satisfies
$F\ge U_{j-1}$ (which holds at $U_1$ because reaching $U_1$ required a step
from a base at least $B$), and let $\Sg AD\preccurlyeq F$ be the chosen head.
Since $DU_j\le U_{j+1}$ and both $D$ and $U_{j-1}$ lie below $F$, comparing
their rays forces $D\le U_{j-1}$. If $D<U_{j-1}$, the ray from $U_{j-1}$ down
to $D$ passes through $\Sg AD$ by adjacency inside $\downarrow F$, so the new
product $(AU_j)(DU_j)$ lies at or below $U_{j+1}$. Once a product $PV$
satisfies $PV\le U_{j+1}$, every subsequent choice $\Sg CD'\preccurlyeq P$
with $D'V\le U_{j+1}$ similarly forces $P\rays\Sg CD'$ and thus
\[
           D'V<(CV)(D'V)\le PV\le U_{j+1},
\]
keeping the base strictly below $U_{j+1}$ indefinitely. Hence $D=U_{j-1}$, and
the next coefficient $AU_j>U_j$ preserves the induction hypothesis.
\end{proof}

\begin{cor}\label{cor:tail}
Suppose two histories share the same initial base $X$ and final base $W$, and
one of them has an ending~\eqref{eq:tail}.
\begin{enumerate}
\item If $B<X$, their final coefficients $F_k$ and $F'_{k'}$ are equal.
\item If $B=X$, each final coefficient has the form $PV$ with $V=U_{l-1}$ and
$\lambda(P)<\lambda(f)$ for its own initial coefficient $f$. Moreover,
$f\in D_s$ implies $P\in D_s$, and $f\in D_{s+1}\cap\Lambda(X)$ implies either
$P\in D_s$ or $P\in D_{s+1}\cap\Lambda(V)$.
\end{enumerate}
\end{cor}
\begin{proof}
By \lem{lem:sync}, both histories select a head $\Sg AB$ at $U_1$. When $B<X$,
both heads are the unique immediate successor of $B$ below $X$ and therefore
coincide; equal coefficients and the forced second children then yield equal
heads at every remaining step.

When $B=X$ and $U_1=Z_j$, we have $A_0\rays\Sg A$ if $j=1$; if $j>1$, then
both $Z_1$ and $\Sg AX$ lie below $F_j$ with $Z_1>X$, so
$\Sg AX\le Z_1=B_0 X$ and hence $B_0\rays\Sg A$. Each subsequent first child
$P'$ satisfies $P\rays\Sg P'$ from the previous one $P$. Since
$B_0\preccurlyeq f$ and either $A_0\preccurlyeq f$ or $\lambda(A_0)<\lambda(f)$,
the strict drop $\lambda(P)<\lambda(f)$ follows from~\eqref{eq:drop}. Closure
of $D_s$ under head children gives the first membership claim. For the second,
$B_0\le f$ and~\eqref{eq:unordered} place $A_0,B_0$ in $D_s$ or
$D_{s+1}\cap\Lambda(X)$ by \lem{lem:lambda}, and the remaining steps move
downward while $X\le V$.
\end{proof}

\section{Correctness for unequal inputs}\label{sec:descent}

\begin{theorem}\label{thm:intersection}
For all finite closed terms $P,Q\in\mathcal T$, one has $P\E Q$ if and only if
$P\J Q$.
\end{theorem}
\begin{proof}
Working in the quotient $\mathcal T/{\J}$, we prove that $\mathcal E$
coincides with equality on $D_n\times D_m$ by lexicographic induction on
$(\max(n,m),\min(n,m))$. Index $0$ is settled immediately by the B\"ohm tree
of $\Sg$, and index $\omega$ reduces to a smaller index inside the union
$D_\omega=\bigcup_{k<\omega}D_k$. Let $n=s+1$ and $m=t+1$; the outer induction
hypothesis gives equality on
\begin{equation}\label{eq:outer}
 D_s\times D_s,\quad D_s\times D_m,\quad
 D_n\times D_t,\quad D_t\times D_t.
\end{equation}
Throughout the proof we apply \lem{lem:transfer} repeatedly, preserving paths
from \propn{prop:rank} and \lem{lem:origin} by common refinement. Note that
any two $\mathcal E$-related points comparable with a given cut $V$ must agree
as soon as either lies at or below $V$, since they then lie on a common chain.

\medskip\noindent\textit{Common initial base.}
Consider first a clash~\eqref{eq:clash} arising from two histories with the
same heavy initial base $X$ and initial coefficients $f,g$, and suppose $W>X$
(so both histories are nonempty). We show how to place $L$ and $L'$ in two new
history intervals over a common base while decreasing $(\lambda(f),\lambda(g))$
componentwise with at least one strict decrease.

If either history has an unordered last step producing an ending~\eqref{eq:tail},
we cannot have $B<X$, since \corol{cor:tail} would then place $L$ and $L'$
below the same final coefficient. Hence $B=X$, and \corol{cor:tail} yields
$L\le PV$ and $L'\le P'V$ with both $\lambda(P)<\lambda(f)$ and
$\lambda(P')<\lambda(g)$; since $L\ne L'$, both must strictly exceed $V$, so
$L\in\M_V(P)$ and $L'\in\M_V(P')$. Otherwise no such ending occurs. By
\lem{lem:origin} and \lem{lem:cone}, both last steps cannot be ordered, and
every unordered last step must be a single step from its initial edge.
Replacing each unordered side's initial coefficient $f$ by its first child
$A_0$ (which strictly decreases $\lambda$ by~\eqref{eq:drop}) while keeping
the initial coefficient on an ordered side places $L$ and $L'$ in the
corresponding intervals over $X$: both points exceed $X$ because the final
coefficients lie above $X$, and interval membership follows from~\eqref{eq:last}
on an unordered side and \lem{lem:origin} on an ordered side.

We apply this descent in three successive modes. In each row of the table
below, assume $X$ is heavy, $P\in\M_X(f)$, $Q\in\M_X(g)$, and $P\E Q$; we
claim $P=Q$:
\begin{equation}\label{eq:modes}
\begin{array}{cl}
 \mathrm{I} & f,g\in D_s,\\
 \mathrm{II} & X\in D_n,\ f\in D_s,\ g\in\Lambda(X)\cap D_n,\ Q\in D_m,\\
 \mathrm{III} & (f,X)\text{ and }(g,X)\text{ are starting edges at }n\text{ and }m,
                       \text{ respectively}.
\end{array}
\end{equation}
In each mode we induct on the pair of measures $(\lambda(f),\lambda(g))$. If
$P\ne Q$, apply \lem{lem:transfer} to obtain a clash~\eqref{eq:clash} over
$W\ge X$ using the two histories:
\begin{enumerate}[label=\Roman*.]
\item If $W=X$, then $L,L'\in D_s$, contradicting~\eqref{eq:outer}. If $W>X$,
all newly obtained initial coefficients remain in $D_s$ by closure under cuts
and head children, so the inner induction applies to $L,L'$.
\item Retain a stage-$m$ path for $Q$, ensuring $L'\in D_m$. If $W=X$, then
$L\in D_s$ and $L'\in D_m$, contradicting~\eqref{eq:outer}. If $W>X$, the new
base lies in $D_n$ by the first history and the new left coefficient stays in
$D_s$. On the right, the new coefficient is either small at $n$ or lies in
$D_n$ and in the enlargement $\Lambda$ of the new base: for a synchronized
ending this follows from \corol{cor:tail}, while for a single unordered step
it follows from~\eqref{eq:unordered} and $\Lambda(B_0)\subseteq\Lambda(X)$
(as $B_0\le g$). Mode~I resolves the small case and the inner induction
resolves the remaining case.
\item Both histories stay within their respective stages by \propn{prop:rank}.
If $W=X$, either one initial coefficient is small (ruled out by~\eqref{eq:outer})
or both $L$ and $L'$ lie in $\Lambda(X)$ (ruled out by \lem{lem:cone}). If
$W>X$, every unordered last step supplies a new starting edge by
\propn{prop:rank}, and any synchronized ordered last step has its first child
bounded by $U_{l-2}\le V$ and therefore also supplies a starting edge; the
inner induction then yields $L=L'$.
\end{enumerate}
In particular, two histories from starting edges sharing the same initial base
$X$ can never produce a clash~\eqref{eq:clash}: the case $W=X$ is the base
case of Mode~III, while for $W>X$ the descent step reduces $L,L'$ to Mode~III
over the new common base.

\medskip\noindent\textit{Comparison with the chain below $W$.}
For any history from a starting edge at $n$ ending in an unordered last
step~\eqref{eq:last}, we have
\begin{equation}\label{eq:barrier}
 P\le aV,\quad Q\le W,\quad Q\in D_m,\quad P\E Q
                       \quad\Longrightarrow\quad P=Q .
\end{equation}
Indeed, we may assume $P,Q>V$. If $a$ is not small at $n$, then~\eqref{eq:unordered}
makes $a\in\Lambda(b)\setminus\downarrow b$ cold, contradicting~\eqref{eq:cold}.
If $a$ and $b$ are both small, Mode~I applies; otherwise $a$ is small and
$b\in\Lambda(V)\cap D_n$ by \propn{prop:rank}, so Mode~II applies. By
symmetry, the same holds with the two stages $n$ and $m$ interchanged.

\medskip\noindent\textit{Different initial bases.}
Suppose next that a clash~\eqref{eq:clash} arises from starting edges $(f,X)$
at stage $n$ and $(g,Y)$ at stage $m$ with $X<Y\le W$. We rule this out by
lexicographic induction on the triple
\begin{equation}\label{eq:triple}
 \bigl(\lambda(g),\
    \#\{Z\in\A(Y):X<Z<Y\},\ \lambda(f)\bigr),
\end{equation}
whose middle coordinate is finite by \propn{prop:finite}.

If $W=Y$, then $g$ cannot be small at $m$ by~\eqref{eq:outer}, so
$L'\in\Lambda(W)$. Because the first history is nonempty, $L$ is comparable
with $X$. If $L\le X$, then $L\le W$ and \lem{lem:cone} gives $L=L'$.
Otherwise, transferring the cut $X<L$ to $L'$ produces a partner $\mathcal E$-related
to $X$ inside $\Lambda(W)$, which must be $X$ itself by \lem{lem:cone}. Hence
$L'$ and $W$ share the heavy cut $X$, forcing $L'\le W$ by \lem{lem:lambda};
now \lem{lem:cone} (if the first history ends in an ordered step) or~\eqref{eq:barrier}
(if it ends in an unordered step) yields $L=L'$.

Assume therefore that $W>Y$, so both histories are nonempty and at least one
last step is unordered. Two cases synchronize the final step immediately:
\begin{enumerate}
\item The first history ends in an unordered step and $V>Y$. Choosing $j$ in~\eqref{eq:tail}
with $U_j\le Y<U_{j+1}$, we have $j\le l-2$, so \lem{lem:sync} applies to the
tail sequence starting at $U_j$.
\item The second history ends in an unordered step with an ending~\eqref{eq:tail}
satisfying $B<Y$. Then $\Sg AB\le Y$ is unordered, so $X<B$ would contradict
\lem{lem:origin} for $Y\le W\in\M_X(f)$; hence $B\le X$, and \lem{lem:sync}
applies to the first history.
\end{enumerate}
In both cases the final steps share a base $V$ and second child $b\le V$. Each
side's first child forms a starting edge at $V$ (by \propn{prop:rank} if
unordered, and because $a\le b\le V$ if ordered), and since $L\ne L'$ both
must exceed $V$, so Mode~III forces $L=L'$.

In all remaining cases, retain the original starting edge on any ordered side
and replace an unordered side by $(a,V)$ from~\eqref{eq:last}. The resulting
starting edges $(f',X')$ and $(g',Y')$ satisfy
\[
                       X\le X'\le Y\le Y'<W .
\]
Each of $L,L'$ is comparable with its new base, and neither can lie at or
below that base (otherwise it would lie below $W$, and the opposite side would
force $L=L'$ by \lem{lem:cone} or~\eqref{eq:barrier}). Thus
$L\in\M_{X'}(f')$ and $L'\in\M_{Y'}(g')$. Transferring the cut $Y'<L'$ to $L$
yields a partner equal to $Y'$ itself (using $\C(W)$ if the first side is
ordered, and~\eqref{eq:barrier} with $Y'\in D_m$ if it is unordered), so
$Y'<L$ as well. If $X'=Y'$, Mode~III gives $L=L'$. Otherwise, retaining both
origins and applying \lem{lem:transfer} above $Y'$ produces a new
clash~\eqref{eq:clash}.

We verify that the measure~\eqref{eq:triple} strictly decreases. If the second
side is unordered, it either took a single step or ended with $B=Y$, so
$\lambda(g')<\lambda(g)$ by~\eqref{eq:drop} or \corol{cor:tail}. If the
second side is ordered, then $Y'=Y$ and $g'=g$, while the first side is
unordered: when $X<X'<Y$, the new base $X'$ belongs to the old middle set
(since one left multiplication carries $X'$ to $W\ge Y$) and is omitted from
the new one; when $X'=X$, the first history took a single unordered step,
giving $\lambda(f')<\lambda(f)$. This completes the induction on~\eqref{eq:triple}.

\medskip\noindent\textit{Arbitrary inputs.}
Finally, suppose $P\in D_n$ and $Q\in D_m$ are distinct and satisfy $P\E Q$.
Retaining their stage paths in \lem{lem:transfer} produces a clash~\eqref{eq:clash}
in which neither $L$ nor $L'$ can be small by~\eqref{eq:outer}. By
\propn{prop:rank}, both edges arise from starting edges whose bases are
comparable below $W$. The common-base and different-base cases exclude all
possibilities, completing the outer induction. By coverage (\propn{prop:rank}),
$\mathcal E$ coincides with equality on all of $\mathcal T/{\J}$.
\end{proof}

\section{Termination and the decision theorem}\label{sec:conclusion}

We now return to literal finite terms in $\mathcal T$. A common reduct $t$ of
$a$ and $b$ is \emph{least} if it reduces to every other common reduct of $a$
and $b$. Define the left-nesting depth $d_L$ recursively by
\[
 d_L(\Sg)=0,\qquad d_L(fz)=\max\{1+d_L(f),d_L(z)\}.
\]
\begin{prop}\label{prop:positive}
Every convertible pair $a\J b$ has a unique least common reduct $t$. For every
$n\ge d_L(t)$, $\Test_n(a,b)$ returns $\yes(t)$, and at any smaller depth any
positive answer also returns~$t$.
\end{prop}
The proof in \apx{app:witness} identifies the successive cuts of $t$ with the
coefficient pairs produced by $\Row(a,b)$, so each recursive call computes a
left subtree of $t$.

\begin{proof}[Proof of \thm{thm:main}]
Each call $\Test_n(a,b)$ terminates by \lem{lem:rowhalts} and induction on the
depth $n$, and every $\yes$ answer returns a valid common reduct by
\apx{app:witness}. If $a\J b$, no depth can return $\no$ because every $R_n$
contains $\J$, and \propn{prop:positive} guarantees that $\Test_n(a,b)$
accepts once $n\ge d_L(t)$. Conversely, if $a\not\J b$, then
\thm{thm:intersection} provides some $n\ge 1$ with $(a,b)\notin R_n$, at which
depth $\Test_n(a,b)$ returns $\no$ by \sect{sec:row}. Thus the outer loop
terminates with the correct answer on every input pair.
\end{proof}
\clearpage

\appendix
\section{Head evaluation, rays and root jumps}\label{app:heads}

\subsection{Backward evaluation}
Throughout this appendix we work with literal finite terms in $\mathcal T$.
Head evaluation is defined by the finite derivation system whose axioms
evaluate $\Sg$, $\Sg x$, and $\Sg xy$ to themselves, together with the single
inference rule
\[
 \frac{f\hd\Sg xy\qquad (xz)(yz)\hd V}{fz\hd V}.
\]
This relation is deterministic and yields an ordinary reduction sequence. A
\emph{batch} contracts a (possibly empty) set of pairwise disjoint redexes.
We claim that if $a$ reduces to $b$ in one batch and $b\hd V$, then $a\hd V'$
for some head $V'$ that reduces to $V$ in one batch. We induct on the
derivation of $b\hd V$: if the batch contracts the outer root redex, that
contraction can be prefixed as the first root jump; otherwise the induction
hypothesis applies first to the left operand and then to the jumped term
(duplicating the batch on the argument in both copies). For a head axiom, the
batch acts strictly inside the children unless it contracts the root, which is
already covered. Iterating this lemma gives backward head evaluation for
arbitrary reductions. Conversely, if $a$ evaluates to a head and $a\red b$,
confluence joins $b$ to a reduct of that head, which retains its arity, so the
backward lemma applies to $b$. Consequently, head existence, head arity, and
the conversion classes of head children are invariant under conversion.

\subsection{Deciding whether a head exists}
Every head reached via at least one root jump is binary. If $fz$ evaluates to
$\Sg xy$ using at least one jump, the final jump has the form
$\Sg\Sg p\,x\to\Sg x(px)$; hence $y=px$, and $z$ is a literal right suffix of
$x$ because the successive last arguments have the form $v,bv,\ldots$. In
particular, a literal head of the form $\Sg a\Sg$ must already appear on the
way, and reaching a head $\Sg\Sg b$ by a jump requires exactly one root jump
with $z=\Sg$. Writing $D(f)$ to mean that $f\hd\Sg\Sg b$ for some $b$, we
obtain
\begin{equation}\label{eq:twoS}
 D(fz)\ \Longleftrightarrow\ f=T_2\ \text{ or }\
       (z=\Sg\ \text{ and }\ D(f)).
\end{equation}
By the same recursion, $f\hd\Sg\Sg b$ implies the leaf-count identity
$|f|=2+|b|$.

For towers $T_h$ ($h\ge 1$), induction on $h$ (shifting the first two terms of
the recurrence after each contraction) yields the formula
\begin{equation}\label{eq:tower}
 (\Sg T_h b)z\hd\Sg q_{h-1}q_h,\qquad
 q_0=z,\quad q_1=bz,\quad q_{r+2}=q_r q_{r+1}.
\end{equation}
Any product of two wide terms that has a head must have a binary head with
both children wide: for a literal head this is immediate from the shape of the
left operand, and for a jumped head it follows from the right-suffix
observation above. No product $(uv)w$ of three wide terms can have a head:
otherwise the head of $uv$ has wide children $x,y$, and the strictly smaller
evaluation derivation of $(xw)(yw)$ would exhibit another product of three
wide terms, contradicting induction on derivation height.

Call a term $f$ \emph{ready} if it is $\Sg$ or $\Sg x$, or evaluates to
$\Sg T_h b$ for some $h\ge 1$ and $b$; call all other terms \emph{dull}. For
every wide term $z$,
\begin{equation}\label{eq:wide}
 fz\text{ has a head}\ \Longleftrightarrow\ f\text{ is ready},
 \qquad
 fz\text{ is ready}\ \Longleftrightarrow\ f\text{ is a tower}.
\end{equation}
The first equivalence follows from~\eqref{eq:tower} and the three-wide-term
obstruction; the second follows because a tower first child after a jump would
contain $z$ as a right suffix. In particular, every product of two wide terms
is dull, and in~\eqref{eq:tower} with $z$ wide, $q_2$ and $q_3$ are dull while
$q_r$ is headless for all $r\ge 4$.

For a tower argument $z$, the readiness criterion becomes
\[
\begin{split}
 fz\text{ is ready}\quad\Longleftrightarrow\quad&
 f\text{ is a tower, or } D(f),\\
 &\text{or } f=\Sg p\Sg\text{ and }(pz)(\Sg z)\text{ is ready}.
\end{split}
\]
Indeed, if $f\hd\Sg ab$ with $b\ne\Sg$, then $bz$ is wide, so~\eqref{eq:wide}
forces $az$ to be a tower and hence $a=\Sg$. The exceptional third clause can
trigger at most twice in succession, because the resulting left operand ends
in $z$ and the next one in $\Sg z$. Combined with~\eqref{eq:twoS}, this
decides readiness.

We can now decide whether $fz$ has a head. Recursively test $f$ first and
evaluate its head if it exists. In the binary case $f\hd\Sg ab$ with
$b\ne\Sg$, test whether $az$ is ready via~\eqref{eq:wide}. If $f=\Sg a\Sg$
and $z\ne\Sg$, test the smaller term $az$ and extend its head to
$(az)(\Sg z)$ by the nonexceptional rule (as $az$ cannot have head
$\Sg p\Sg$). Finally, if $f=\Sg a\Sg$ and $z=\Sg$, test the jumped term
$(a\Sg)T_2$ directly: its leaf count is unchanged while the sum of $|p|$ over
subterms $p\Sg$ (\apx{app:witness}) strictly decreases. This recursion is
therefore well founded, and whenever it succeeds, ordinary head evaluation
computes the head children.

\subsection{Congruence of tree equality}
Conversion preserves every finite B\"ohm-tree prefix by backward head
evaluation. To verify that $\mathcal B$ is a congruence, let $\mathcal H$ be
the closure of $\mathcal B$ under binary application. We show that whenever
$u\mathrel{\mathcal H}v$ and $u$ has a head, $v$ evaluates to a head of the
same arity with corresponding children related by $\mathcal H$. For a
generating pair in $\mathcal B$ this is immediate by definition. For an
application, we induct on the head evaluation derivation of $u$, comparing
left operands first: a literal unary or binary head exposes a matching
nullary or unary head on the left operand, which must itself be literal, while
for a root jump both jumped terms remain related by $\mathcal H$, so the
second premise yields the result. Symmetry handles divergence, and induction
on prefix depth gives $\mathcal H\subseteq\mathcal B$.

\subsection{Rays whose first children are towers}
Restrict the ray step $\rho$ to transitions $t\hd\Sg xy\ray y$ for which the
first child $x$ is a tower. We prove that this restricted relation is well
founded.

Suppose $(az)(bz)\hd\Sg xy$ with $x$ a tower. Then $z$ is a tower, $y=px$ for
some $p$, and $x\ne\Sg$ unless $a=z=\Sg$; moreover, $p$ is a tower whenever
$a,z\ne\Sg$. For a literal head we have $a=\Sg$ and $x=z$. For a jump, write
$az\hd\Sg uv$ and apply the claim inductively to $(u(bz))(v(bz))$, which
shows that $bz$ is a tower and $x\ne\Sg$; for the final claim only $u=\Sg$
requires checking, and when $z\ne\Sg$,~\eqref{eq:twoS} forces $a=T_2$ and
$v=z$, giving the head $\Sg(bz)(z(bz))$ with tower $p=z$.

For a tower argument $z$, we prove well-foundedness at $fz$ by lexicographic
induction on $({\bf1}_{z=\Sg},|f|)$. A literal binary head steps to $z$. If
$f\hd\Sg ab$ with $a=\Sg$, the next term is $bz$ with $|b|<|f|$
by~\eqref{eq:twoS}. Otherwise the preceding paragraph yields a next term $px$:
if $z=\Sg$ then $x\ne\Sg$ lowers the first induction entry, while if $z\ne\Sg$
then $px$ is a product of two towers and admits at most one further restricted
step. For general arguments $z$, structural induction applies directly, since
a literal binary head steps to $z$ and a nonliteral head with tower first
child forces $z$ to be a tower. We write $v\triangleleft f$ if $v$ is reached
from $f$ by one or more such restricted steps.

\subsection{Classification of infinite rays}
Call a term $t$ \emph{exceptional}, written $\Exc(t)$, if its ray is infinite
and avoids every literal pair $Z_{m,n}$. Every exceptional term is wide. Since
the family $\{Z_{m,n}\}$ is closed under $\rho$ by~\eqref{eq:z}, for any
binary head $\Exc(t)$ is equivalent to $\Exc(\rho(t))$; in particular,
$\Exc(fz)$ with $f\hd\Sg ab$ implies $\Exc((az)(bz))$.

For each fixed $g$, one of the following three implications holds uniformly
for all wide terms $z$:
\begin{equation}\label{eq:route}
\begin{array}{lll}
 \mathrm{P} & \Exc(gz)\Rightarrow \Exc(z),\\
 \mathrm{S}_b & \Exc(gz)\Rightarrow \Exc(z(bz)),&
       b=\Sg\text{ or } b\triangleleft g,\quad
       b=T_2\Rightarrow g=G_m\text{ for some }m,\\
 \mathrm{D} & \Exc(gz)\Rightarrow \Exc(z(z(T_2 z))).
\end{array}
\end{equation}
We verify~\eqref{eq:route} by induction on $\triangleleft$. If $g$ has no
binary head, only $g=\Sg a$ can yield an exceptional product, giving~$\mathrm{P}$.
A binary head with wide first child is ruled out by~\eqref{eq:wide}. For
$g\hd\Sg T_h b$, apply~\eqref{eq:tower}: at $h=1$ the condition passes to $bz$
and inherits its implication; at $h=2$ we get $\mathrm{S}_b$, where the
special clause for $b=T_2$ holds because a head $\Sg T_2 T_2$ can only be
literal and a head $\Sg\Sg G_m$ can only be $G_{m+1}$ (since $G_m$ does not
end in a right child $\Sg$). At $h=3$ we need $\Exc((bz)(z(bz)))$: wide $b$ is
impossible, $b=\Sg$ and $b=T_2$ give $\mathrm{S}_{\Sg}$ and $\mathrm{D}$,
respectively, $b=T_3$ requires $\Exc(v(zv))$ for $v=z(bz)$ (excluded by the
three-wide-term obstruction), and $b=T_r$ with $r\ge 4$ applies~\eqref{eq:tower}
to $(bz)v$ starting with the two wide products $v,zv$, whose term at index
$r-1\ge 3$ is headless. Finally, at $h\ge 4$ the term $q_h$ is already
headless.

We now prove that $\Exc(gz)$ always implies $\Exc(z)$ for wide $z$. Call a
term $u$ \emph{inert} if $\Exc(uv)$ fails for every wide $v$; every product of
two wide terms is inert, and for wide inert $u$,~\eqref{eq:route} yields
$\Exc(gu)\Rightarrow\Exc(u)$ immediately. Furthermore, $\Exc(g(\Sg z))$ never
holds for wide $z$: inducting on $\triangleleft$ via~\eqref{eq:route}, case
$\mathrm{P}$ is immediate, $\mathrm{S}_b$ yields $\Exc(b(\Sg z))$ after taking
a second child, and $\mathrm{D}$ reduces after three second children to
$\Exc(\Sg z)$.

Whenever $t$ has type $\mathrm{S}_b$ or $\mathrm{D}$, $\Exc(tu)$ fails for
every wide inert $u$, since either conclusion requires $\Exc(uv)$ for a wide
$v$. For wide $t$ of type $\mathrm{S}_b$ with wide $b$, we obtain the two
exclusions
\begin{equation}\label{eq:exclude}
       \neg\Exc(t(pt))\ \text{ for all }p,\qquad
       \neg\Exc(t(t(T_2 t))).
\end{equation}
The second follows from inertness of $t(T_2 t)$. For the first, $\mathrm{S}_b$
would yield $\Exc((pt)v)$ where $v=b(pt)$ is wide and inert: wide $p$ violates
the three-wide-term obstruction, $p=\Sg$ requires $\Exc(b(\Sg t))$, $p=T_2$
requires $\Exc(tv)$, $p=T_3$ requires $\Exc(v(tv))$, and higher towers $p=T_r$
($r\ge 4$) start a recurrence at $v,tv$ that becomes headless by index three.
In particular,~\eqref{eq:exclude} holds for $t=T_r z$ with $z$ wide and
$r\ge 3$ (via $\mathrm{S}_z$ at $r=3$ and inertness for $r\ge 4$). Whenever $t$
satisfies~\eqref{eq:exclude},~\eqref{eq:route} immediately gives
$\Exc(gt)\Rightarrow\Exc(t)$.

Next we show $\Exc(z(T_2 z))\Rightarrow\Exc(z)$ for wide $z$. Apply~\eqref{eq:route}
to $z$ with argument $u=T_2 z$: case $\mathrm{P}$ yields $\Exc(u)$ and hence
$\Exc(z)$; case $\mathrm{D}$ yields $\Exc(u(u(T_2 u)))$ and hence
$\Exc(z(u(T_2 u)))$, impossible since $u(T_2 u)$ is inert; and case
$\mathrm{S}_b$ yields $\Exc(z(bu))$, where wide $b$ makes $bu$ inert, $b=\Sg$
contradicts the unary exclusion, $b=T_2$ forces $z=G_m$ (making $z(T_2 z)$ a
literal pair $Z_{m,m+1}$), and any taller tower $b$ applies $\mathrm{S}_b$ a
second time to $z(bu)$, contradicting~\eqref{eq:exclude} for $bu$.

Inducting on $\triangleleft$ for $g$ in~\eqref{eq:route} now completes the
wide-argument claim: case $\mathrm{D}$ passes through the inert argument
$z(T_2 z)$ to the diagonal implication just proved; case $\mathrm{S}_b$ with
wide $b$ uses inertness of $bz$ to deduce $\Exc(bz)$ and applies induction;
$b=\Sg$ and $b=T_2$ follow from the unary exclusion and the diagonal case; and
taller towers $b$ use~\eqref{eq:exclude} to deduce $\Exc(bz)$ and then
$\Exc(z)$ via a second child.

It remains to handle tower arguments. First note that for wide $x$, $z\ne\Sg$,
and wide $u$, the condition $\Exc((xz)u)$ forces $xz\hd\Sg T_2 b$ for some
$b$: indeed $xz$ must have a binary head with tower first child, which cannot
be literal because $x$ is wide; the right-suffix observation rules out first
child $\Sg$, and for first child $T_3$ forces the second child to have the
form $p T_3$ (neither $\Sg$ nor $T_2$), which the $h=3$ analysis above
excludes, while $h\ge 4$ is impossible. In particular, if $\Exc(xz)$ also
holds, then $xz$ satisfies~\eqref{eq:exclude} (being either inert or of type
$\mathrm{S}_b$ with exceptional, hence wide, $b$).

Suppose $z$ is a tower other than $\Sg$ and $\Exc(gz)$ holds. Then
$g\hd\Sg xy$. If $y\ne\Sg$, then $yz$ is wide, so $\Exc((xz)(yz))$ implies
$\Exc(yz)$ by the wide-argument result. This forces $y$ to be wide (a tower
$y$ would either imply $\Exc(z)$ or prevent $yz$ from having a binary head).
Moreover $x$ cannot be wide, since the forced head of $xz$ would then give
$\Exc((yz)(b(yz)))$, contradicting~\eqref{eq:exclude} for $yz$. Thus $x$ is a
tower and $y\triangleleft g$, which cannot repeat indefinitely. If instead
$y=\Sg$, we pass to $\Exc((xz)(\Sg z))$, whose new left operand has literal
bottom suffix $T_2$; because every root jump retains its last argument on the
right, this suffix persists along head evaluations and second-child steps, so
$y=\Sg$ can occur at most once. This rules out all tall towers.

Finally, for $z=\Sg$, assume the ray of $g$ stops or reaches a literal pair.
Whenever $g\hd\Sg xy$ with $y\ne\Sg$, the wide-argument result passes
$\Exc(g\Sg)$ to $\Exc(y\Sg)$; a second child $\Sg$ leads after a jump to a
tall tower argument, while a stopped ray terminates. At a literal pair,~\eqref{eq:z}
gives $\Exc((G_j\Sg)(Z_{p,q}\Sg))$, which is impossible because $G_j\Sg$ is
inert (for $j=0$ its head has wide first child $T_2\Sg$, and for $j+1$ it
evaluates to $\Sg\Sg(G_j\Sg)$, so induction applies). Structural induction on
$gz$ now applies the wide-argument result to $z$ and the $z=\Sg$ case to $g$,
ruling out exceptional terms altogether and proving the ray classification.

The terms $G_n$ are distinct normal forms with distinct finite B\"ohm trees.
Along~\eqref{eq:z}, the first child $G_n$ repeats until the first index hits
zero, at which point the label advances to $G_{n+1}$. Two tree-equal infinite
rays exhibit identical first-child labels at every step, so once both have
entered $\{Z_{m,n}\}$, the first subsequent label change synchronizes their
literal states. This proves invariance of the clock $c$ in \sect{sec:row}, and
head decidability together with syntactic recognition of $Z_{m,n}$ makes the
classification computable.

\subsection{Finiteness of root jumps}
Any term possessing a head admits only finitely many successive root jumps by
its head evaluation derivation. Consider a product $(uv)w$ of three wide
terms. If two jumps are possible, both last arguments become products of wide
terms and are therefore dull; we may thus assume $v$ and $w$ are dull. If $uv$
has a binary head, then either $u=\Sg a$ or $u\hd\Sg T_h b$. In the first
case, one jump gives $(aw)(vw)$ with $a$ wide and $w,vw$ dull, allowing
induction on $|u|$. In the second case, setting $q_0=v$ and $q_1=bv$
in~\eqref{eq:tower}, a jump produces left operand $q_{h-1}w$, which is
headless for $h=1$ or $h\ge 3$. At $h=2$ it equals $(bv)w$, which is headless
for wide $b$; for $b=\Sg$, one further jump yields a left operand starting
with $v$ applied to a wide term; and for a tall tower $b$, applying~\eqref{eq:tower}
to $q_0=w,q_1=vw$ produces two dull terms followed solely by headless terms,
so one more jump yields a headless left operand.

For arbitrary $fz$ with $z$ wide, a jump yields $(xz)(yz)$, which either has a
head (if $x$ is a tower) or is a product of three wide terms (otherwise). In
general, any jump makes the new last argument an application; once the last
argument differs from $\Sg$, the next left operand $xz$ cannot have head
$\Sg a\Sg$, so after at most one more jump the last argument becomes wide
unless jumps stop earlier. Because tree-equal factors perform jumps in lockstep with tree-equal resulting
factors by congruence, $h(fz)$ is finite and depends only on $\bt(f)$ and
$\bt(z)$.

\section{Deciding equality of B\"ohm trees}\label{app:trees}

We decide B\"ohm-tree equality by searching for a finite equality proof:
literally identical terms pass, pairs of headless terms pass, and two heads of
the same arity pass whenever all corresponding children pass. Soundness
follows directly from the definition of $\bt$. To prove completeness, we first
reduce every term to a syntactic normal-form grammar in which all infinite
branches can be classified explicitly.

\subsection{Finite presentations}
Call a tower $T_h$ \emph{tall} when $h\ge 2$. A \emph{chain} is a normal term
generated inductively by
\[
  \Sg T_h T_d\quad(h,d\ge 2),\qquad
  \Sg T_h p\quad(h\ge 1,\ p\text{ a chain}),
\]
and we write $d(p)$ for the final tower $T_d$ of a chain $p$. A
\emph{presentation} is any headless term, $\Sg$, $\Sg x$ or $\Sg xy$ with
presented children, a product $pq$ of two chains, or $Z_{m,n}\Sg$. Call a term
\emph{representable}, written $F(t)$, if it reduces to a presentation.

\begin{lemma}\label{lem:forest}
Every finite term in $\mathcal T$ is representable.
\end{lemma}
\begin{proof}
It suffices to prove closure of $F$ under application. Applying any tower to a
representable argument yields a representable term directly by the grammar
(tower status is invariant under reduction, since reaching a tower requires
successive literal unary heads).

\smallskip\noindent\emph{Wide arguments.}
Suppose first that $z$ is wide, dull, and representable; we prove $F(gz)$ by
induction on a presentation of $g$. Headless terms, $\Sg$, unary terms, and
both special forms are immediate because chain products and $Z_{m,n}\Sg$ are
dull (by~\eqref{eq:z}, $Z_{m,n}u$ jumps to a product of wide terms for every
$u$). In the binary case, only $g=\Sg T_h b$ requires verification. In the
recurrence~\eqref{eq:tower}, $F(q_1)$ holds by induction and $q_2$ is
headless. For $q_3$, a wide $b$ yields a headless term, $b=\Sg$ yields
$\Sg z q_2$, and a tall tower $b$ applies~\eqref{eq:tower} to $(bz)q_2$
starting from the two headless terms $q_2, z q_2$; all $q_r$ with $r\ge 4$ are
headless. This establishes closure for dull arguments.

For an arbitrary wide representable $z$, it now suffices in the binary case to
check $F(q_1)$ and $F(q_2)$, since $q_2$ is dull. In particular, $F(g(\Sg z))$
follows by induction on a presentation of $g$, as $q_2$ is then a binary head.

Assume now that $g$ is presented and $F(gz)$ fails. We claim that $g$ is a
chain and $F(z(cz))$ fails for some tall tower $c$. The only remaining case is
$g=\Sg T_h b$: if $F(bz)$ fails, induction on $b$ gives the claim; otherwise
$h\ge 2$ and $F(z(bz))$ must fail, which excludes wide $b$ (making $bz$ dull)
and $b=\Sg$ (covered above), leaving a tall tower $c=b$. Taking $z$ itself to be presented and applying the claim to $z(cz)$ shows that
$z$ is also a chain; hence $gz$ is already a presentation, contradicting the
failure of $F(gz)$. Reducing both operands to presentations first establishes
wide closure.

\smallskip\noindent\emph{Tower arguments.}
Fix a tower $U$. Call a term $x$ \emph{low} if it ends in the literal right
suffix $T_2$. For low $x$ and wide representable $v$, we have $F((xU)v)$: by
the readiness test of \apx{app:heads}, readiness of $xU$ requires either that
$x$ be a tower or that $x=T_2 b$ with $b$ low; in the latter case, induction
on $|x|$ gives $F((bU)v)$, and after $xU\to\Sg U(bU)$ the recurrence starts
with $v,(bU)v$, where the second term is dull so wide and dull closure handle
the rest.

Next, $F(Z_{m,n}U)$ holds for every pair: $U=\Sg$ is already a presentation,
and for tall $U$,~\eqref{eq:z} reduces $Z_{m,n}U$ to $(G_a U)v$ with
$v=Z_{p,q}U$ wide and dull. We prove $F((G_a U)v)$ by induction on $a$ for any
wide dull $v$ (without assuming $F(v)$). At $a=0$, $(G_0 U)v$ is headless by
the readiness test for low terms; at $a+1$, $G_{a+1}U\to\Sg U(G_a U)$ yields a
recurrence starting with $v,(G_a U)v$ (the second dull and representable by
induction) followed solely by headless terms, and since $U$ is tall both head
children have positive index.

Starting from any low $z$ with $F(zU)$, let $t$ be formed by finitely many
left multiplications by low terms; we claim $F(tU)$. Following the ray of $t$
until it stops or hits a literal pair, induction on head evaluation shows that
whenever $t\hd\Sg ab$, either $F(tU)$ is already known, or else $a=\Sg$ or $a$
is low while $b$ is likewise built from $z$ by low multipliers (a literal
binary head removes the outermost multiplier, and a jump of $fw$ with $f$ low
and $f\hd\Sg xy$ leaves low multipliers $y,xw$ over $w$). Pulling
representability back along jumps, given $F(bU)$, the low-operand argument
handles $(aU)(bU)$ when $a$ is low (as $bU$ is wide) and the grammar handles
$a=\Sg$. A stopped ray above $z$ is headless and pairs were treated above. In
particular, chains and chain products admit right multiplication by $U$, by
starting from the final tower.

Notice also that $(Z_{m,n}\Sg)v$ is headless for every $v$: writing
$w=Z_{p,q}\Sg$, the term $(G_0\Sg)w$ is headless and $(G_{a+1}\Sg)w$ has head
$\Sg w((G_a\Sg)w)$; by the readiness test, $wv$ is dull for all $v$ (as $w$ is
wide, fails~\eqref{eq:twoS}, and is not literally $\Sg p\Sg$), so after a jump
the second child applied to $v$ is wide.

Finally, induct on a presentation $f$ to establish $F(fU)$ and $F(fUV)$
simultaneously for all tall towers $U,V$. For $f=\Sg xy$, wide closure handles
$(xU)(yU)$ when $y\ne\Sg$, and the two-argument induction hypothesis handles
$xU(\Sg U)$ when $y=\Sg$; for $fUV$, the low-multiplier construction with
tower $V$ starts from $yU$ and multiplies by $xU$, using $F(yUV)$. For unary
$f=\Sg x$, the second application reduces to $(xV)(UV)$ with $UV$ wide, and
for a chain product it uses the same low construction from $U$; the remaining
cases are immediate. One final induction proves $F(f\Sg)$, using the tall-tower
result on $(x\Sg)T_2$ when $f=\Sg x\Sg$. Closure under application proves the
lemma.
\end{proof}

\subsection{Infinite branches through chain products}
A \emph{passage} from $t$ to $v$ is a finite head expansion of $t$ in which
every leaf is either a finite B\"ohm tree or the literal term $v$ (a passage
may have zero steps). Say that a binary node \emph{displays} a chain $p$ if
its left child has B\"ohm tree $\bt(p)$. Because chains are normal, distinct
chains have distinct B\"ohm trees, and any term with the same B\"ohm tree as a
normal term reduces to that normal term (by induction on the normal term).
Consequently, a binary node cannot display a chain if its left child is dull,
is a tower, has an infinite B\"ohm tree, or has the form $cv$ with $c$ tall
and $v$ wide and dull (since $v$ would have to reduce to a tall tower or a
chain). Call a passage \emph{quiet} if none of its expanded binary nodes
displays a chain.

For each chain $p$, define the bit $\delta(p)\in\{0,1\}$ and Boolean function
$A_p(e)$ by the table below (where $c$ is a tall tower and $b$ is a chain):
\[
\begin{array}{lcc@{\qquad}lcc}
\toprule
p & \delta(p)&A_p(e)&p&\delta(p)&A_p(e)\\
\midrule
\Sg T_2 c &1&1&T_2 b&1&A_b(e)\\
\Sg T_3 c &0&1&T_3 b&\delta(b)&A_b(e)\\
\Sg T_4 T_2 &0&1&T_4 b&0&e\land A_b(e)\\
\Sg T_4 T_3 &0&e&T_h b,\ h\ge 5&0&0\\
\text{other initial chains}&0&0&&&\\
\bottomrule
\end{array}
\]
Two direct consequences of~\eqref{eq:tower} explain these entries:
\begin{enumerate}
\item For every wide dull term $v$, there is a quiet passage from $pv$ to $v$,
and $\bt(pv)$ is infinite if and only if $\delta(p)=1$ and $\bt(v)$ is
infinite.
\item For any two chains $p,z$, there is a passage from $pz$ to $z(d(p)z)$,
and $\bt(pz)$ is infinite if and only if $A_p(\delta(z))=1$ and
$\bt(z(d(p)z))$ is infinite.
\end{enumerate}
To verify~(1), start~\eqref{eq:tower} with $q_0=v$: then $q_2$ is headless,
and when the second child of $p$ is a chain or tall tower, $q_3$ has a finite
B\"ohm tree by the dull-argument calculation of \lem{lem:forest}. For
$p=\Sg T_2 c$, only $cv$ can carry an infinite branch, passing to $v$ through
a tower child, whereas higher initial heads yield finite trees on both
children. Prefixing a chain $b$ by $T_2$ exposes $v$ directly, prefixing by
$T_3$ passes through $bv$, and higher prefixes yield finite trees; every
internal left child is a tower, dull, or of the form $cv$, so the passage is
quiet.

To verify~(2), for $p=\Sg T_h c$ and $q_0=z$, the term $q_1=cz$ is a normal
chain and $q_2=z(cz)$ is dull. Expanding $q_3=(cz)q_2$ starts a recurrence at
the dull terms $q_2,zq_2$ followed by headless terms: for $c=T_2$ both are
children, for $c=T_3$ only $zq_2$ can be infinite, and for $c=T_r$ ($r\ge 4$)
the tree is finite; by~(1), $q_3$ admits a quiet passage to $q_2$. Reading off
indices $h-1,h$ yields the left half of the table. For a prefixed chain with
inner chain $b$, $q_1=bz$ is dull, $q_2=zq_1$ passes quietly to $q_1$, and
$q_3$ is headless, giving the right half of the table by~(1).

To track displayed chains more precisely, define
\[
 b(p,z)=
 \begin{cases}
 (T_3\,d(p))z &\text{if the innermost initial chain of }p
                 \text{ is }T_3\,d(p),\\
 z(d(p)z) &\text{otherwise}.
 \end{cases}
\]
There is a passage from $pz$ to $b(p,z)$ displaying at most the chain $z$: in
the initial case $h=2$ we stop before displaying $cz$, in the other initial
cases the passage through $q_3$ is quiet, and among prefixes only $T_2$
introduces a display (namely $z$).

Call a chain $p$ \emph{eligible} if $d(p)\in\{T_2,T_3\}$ and $\delta(p)=1$,
and set $g(p)=d(p)p$ and $e(p)=b(p,p)$. Then $g(p)$ is eligible and strictly
larger than $p$, and there is a passage from $e(p)$ to $e(g(p))$ displaying at
most $g(p)$ (since $b(p,g(p))=e(g(p))$). Moreover, there is a fixed term $v_p$
displaying $g(p)$ reached by a quiet passage from $e(p)$: in the first branch
of $b$ take $v_p=e(p)$, while in the second branch $\delta(p)=1$ forces zero
or more $T_3$ prefixes followed by a $T_2$ prefix; stripping the $T_3$
prefixes via~(1) leaves the $T_2$ prefix displaying $g(p)$.

Let $\mathcal R$ be the class of terms admitting, for some eligible $p$, a
passage to $e(p)$ displaying at most $p$. This class contains $p\,g(p)$ for
every eligible $p$ and is closed under taking children with infinite B\"ohm
trees (at $e(p)$ itself we continue to $e(g(p))$, which is strictly larger).
Consequently, at any node in $\mathcal R$ of infinite tree displaying a chain
$q$, the witnessing passage may be taken nonempty and its allowed chain must
be $q$.

Call a pair of tree-equal terms a \emph{gap} if it admits no finite equality
proof. Both terms in a gap have infinite B\"ohm trees, and some pair of
corresponding children forms another gap; following gaps across any finite
passage must arrive at its endpoint. Given a gap inside $\mathcal R$, follow
the first side until it displays some chain $q$. The opposite side must
display the same chain $q$, so both sides admit passages to $e(q)$ displaying
at most $q$, followed by quiet passages to $v_q$ (which displays $g(q)\ne q$).
Tracking the gap forces both sides to hit $v_q$ simultaneously, contradicting
that identical terms have a trivial equality proof.

\subsection{Two families without displays}
Define $\phi(0,n)=(n,n+1)$ and $\phi(m+1,n)=(m,n)$. When $(r,s)=\phi(m,n)$,
iterating $\phi$ produces second coordinate $s$ exactly $r+1$ times before
incrementing to $s+1$, so this stream uniquely determines $(r,s)$.

Set $H_0=T_4 T_3$ and $H_{m+1}=T_3 H_m$. The binary head of $H_m H_n$ has
literal left child $H_r H_s$ and a right child with finite B\"ohm tree
\[
           C_0=\Sg\bot(\Sg\bot\bot),\qquad C_{s+1}=\Sg C_s\bot .
\]
Indeed, for any wide dull $v$,~\eqref{eq:tower} gives $\bt(H_s v)=C_s$: for
$H_0 v$, the children are the headless term $v(T_3 v)$ and
$(T_3 v)(v(T_3 v))$ (whose two children are headless), and prefixing by $T_3$
yields the recursion. Substituting $v=H_r H_s$ gives the right tree. Since the
left children continue indefinitely, B\"ohm-tree equality determines the stream
of $s$ and hence forces literally identical left children, while the finite
right subtrees have a finite proof.

Next set $P_{m,n}=Z_{m,n}\Sg$. By~\eqref{eq:z} and the expansion of
$(G_s\Sg)P_{r,s}$ from \lem{lem:forest}, $\bt(P_{m,n})$ is a right spine of
$s$ binary nodes, each with literal left child $P_{r,s}$, ending in $\bot$.
When $s>0$, the second coordinate stays positive, giving an infinite B\"ohm
tree whose spine lengths along the left children determine the next literal
pair. Adjoining all nonempty tails of these spines produces a second family closed
under infinite children with no gaps (equal spine tails have the same length,
and their repeated left children admit a finite equality proof by the
full-pair case). It is disjoint in
B\"ohm tree from $\{H_m H_n\}$ because the latter has a finite right child
with a head whereas here the right child is headless or infinite; neither
family can form a gap with $\mathcal R$, since every infinite node in these
two families has an infinite left child whereas any gap in $\mathcal R$ must
reach a displayed normal chain.

\subsection{Completeness of the test}
Every presentation admits a finite expansion whose infinite leaves all lie in
the union of $\mathcal R$ and the two display-free families above. Only a
chain product $pq$ with infinite B\"ohm tree needs checking. Applying~(2)
twice yields passages
\[
      pq \ \longmapsto\ q(d(p)q)\ \longmapsto\ p'(d(q)p'),
                 \qquad p'=d(p)q .
\]
Here $d(q)=d(p')$ must lie in $\{T_2,T_3\}$: otherwise the next passage enters
a product with left chain $d(q)p'$ whose gate $A$ vanishes (for $d(q)=T_4$,
the right chain also starts with $T_4$ so its input bit is $0$, and higher
prefixes have $A\equiv 0$), contradicting infinitude. If $\delta(p')=1$, then
$p'(d(q)p')$ already belongs to $\mathcal R$. If $\delta(p')=0$ and
$d(p')=T_2$, one further passage produces an eligible chain; if $\delta(p')=0$
and $d(p')=T_3$, then $A_{p'}(0)=1$ forces $p'=H_m$ by the table, giving the
diagonal $H_m H_{m+1}$. Given any gap between two presentations, following it
first into the union on one side and then on the other (using closure of the
union under infinite children) produces a contradiction.

To decide $\mathcal B$, enumerate reducts of both inputs until presentations
are found (decidable by head evaluation and syntax, and guaranteed to succeed
by \lem{lem:forest}), and then alternate comparing finite B\"ohm-tree prefixes
at depth $d$ with searching for a finite equality proof of depth at most $d$.
Unequal trees disagree at some finite prefix, while equal trees admit a finite
proof. Combined with \apx{app:heads}, this proves \propn{prop:operations}.

\section{Termination of a row}\label{app:rows}

\subsection{Finite subdivision}
Let $\PP$ be the class generated by all unary terms $\Sg b$ together with the
closure rule $f\hd\Sg\Sg p,\ p\in\PP\Rightarrow f\in\PP$. By induction, every
$p\in\PP$ satisfies $pz\rays z$. Call a term $f$ \emph{marked} if $f\hd\Sg xy$
with $x,y\in\PP$. Any ray visits at most one marked term, since all subsequent
terms on the ray lie in $\PP$ whereas a marked term cannot belong to $\PP$.
Both properties are invariant under $\mathcal B$. Throughout this appendix we
retain literal terms in all edge subdivisions.

\begin{lemma}\label{lem:subdiv}
Every spine edge admits a finite refinement whose leaves all belong to the
following three types:
\begin{enumerate}
\item a \emph{stable edge}, whose coefficient has no binary head;
\item a \emph{pair edge} $(Z_{m,n},z)$;
\item a \emph{return edge} $(f,z)$, where $f$ is marked and $z\rays f$.
\end{enumerate}
\end{lemma}

Write $T(f,z)$ to mean that $(f,z)$ admits a finite subdivision using a given
family of allowed stopping edges (always including stable edges). Whenever all
pair edges over base $z$ are permitted, failure of $T(f,z)$ yields
\begin{equation}\label{eq:escape}
 f\rays t,\qquad t\hd\Sg ab,\qquad
 (t,z)\text{ is not a stop},\qquad \neg T(az,bz).
\end{equation}
Indeed, following lower children along the ray of $f$ must either stop or hit
a literal pair, so some upper child must fail before then.

For wide terms $x,y$, abbreviate $A(c,x,y)=T(cx,y)$. By~\eqref{eq:tower}, the
sufficient subgoals below establish $A(c,x,y)$ (all omitted head shapes hold
directly):
\begin{equation}\label{eq:edge}
\begin{array}{cl}
\toprule
\text{head of }c & \text{sufficient conditions for }A(c,x,y)\\
\midrule
\Sg a & T(x,y),\quad A(a,y,xy)\\
T_2 a & A(a,x,y),\quad T(xy,axy)\\
T_3 a & T(x(ax),y),\quad T(axy,x(ax)y)\\
T_4 a & T((ax)(x(ax)),y)\\
\bottomrule
\end{array}
\end{equation}
In the third row, the children are determined by $q_1=ax$ and $q_2=x(ax)$; in
the fourth row, the upper coefficient $q_2 y$ is headless; and at taller
towers $T_h a$ ($h\ge 5$), both subgoals hold automatically because $q_3$ is
dull and $q_r$ is headless for all $r\ge 4$.

\subsection{Headless bases}
Let $M$ and $N$ range over headless terms. Write $B(f)$ if $T(f,y)$ holds for
all wide $y$, $U(f)$ if $T(f,N)$ holds for all headless $N$, and $V(x)$ if
$U(cx)$ holds for all $c$. Allowing only stable stops initially, we establish
four properties:
\begin{enumerate}
\item $B(cMN)$ holds for every $c$: if $c$ is wide then $cMN$ is headless, if
$c=\Sg$ both child coefficients are headless, and for a tall tower $c$ the
recurrence starts with the headless terms $N,MN$. Consequently $V(M)$ holds:
in~\eqref{eq:edge} with $x=M,y=N$, the first two rows descend to smaller $c$
by~\eqref{eq:twoS} and literal unary form, while the last two rows reduce to
$B(aMN)$ or $B(aM(M(aM)))$.
\item If $x$ is dull and $U(x)$ holds, then $V(x)$ holds. In~\eqref{eq:edge},
the first row uses $U(x)$ and $V(N)$ (since $xN$ is headless), the second
inducts along the restricted ray of $c$, and the third and fourth use $V(N)$
and $V(x(ax))$ (with $x(ax)$ headless), respectively.
\item If $y$ is wide and $V(y)$ holds, then $T(cM,y)$ holds for every $c$: the
first and third rows use $V(y)$ at the headless bases $My$ and $M(aM)y$, the
second descends on the restricted ray, and the fourth uses item~1.
\item For every tower $v$, $V(vM)$ holds. First, for any wide $u$ satisfying
$U(u)$, we have $U((vM)u)$: apply~\eqref{eq:edge} with $c=vM,x=u,y=N$, using
$U(u)$ and headlessness of $MN$ for $v=\Sg$, headlessness of $Mu$ and $V(N)$
at $MuN$ for $v=T_2$, $V(Mu)$ and headlessness of $MuN$ for $v=T_3$, and
headlessness of the required coefficient for $v=T_4$ and taller towers.

Setting $x=vM$, we now prove $T(cx,N)$ by induction on the restricted ray of
$c$. In the first row, $U(x)$ follows from $V(M)$, while $xN$ is dull with
$U(xN)$ (from $V(N)$), giving $V(xN)$ by item~2 and hence $T(aN,xN)$ by
item~3. The second row uses induction and $B(vMN)$. In the last two rows,
induction gives $U(ax)$ and hence $U(x(ax))$ by the tower calculation above;
since $x(ax)$ is dull, item~2 also yields $V(x(ax))$ for the fourth row, while
in the third row item~3 applies at $x(ax)N$, which satisfies $V$ just as $xN$
did.
\end{enumerate}
For wide $v$, item~2 yields $V(vM)$ directly from $V(M)$, so $T(cM,vM)$ holds
for all $c,v$ by item~3. By~\eqref{eq:escape}, we conclude that $T(f,M)$ holds
for all $f$, using pair stops only at the original headless base $M$; in
particular, $T(cM,N)$ requires no pair stops at all.

\subsection{Propagation of a failure}
Now allow all pair stops (with or without return stops). For every dull $x$
and wide $y$,
\begin{equation}\label{eq:carry}
 \neg T(cx,y)\quad\Longrightarrow\quad c\in\PP
                                  \text{ and }\neg T(x,y).
\end{equation}
We verify~\eqref{eq:carry} by~\eqref{eq:edge} and induction on the restricted
ray of $c$: in the first row $xy$ is headless, in the second the coefficient
$xy$ is headless, and in the third $x(ax)$ is headless. In the fourth row, put
$w=x(ax)$: if $a$ is wide then $(ax)w$ is headless, if $a=\Sg$ its split
children have coefficients $w,xy$, and for a tall tower $a$ the recurrence at
$(ax)w$ starts with the headless terms $w,xw$. Only the first two rows remain,
giving~\eqref{eq:carry}. In particular, if $x$ is dull with $B(x)$, then
$B(cx)$ holds for all $c$, and~\eqref{eq:escape} gives $T(f,x)$ for every $f$.

Call a term \emph{remote} if no term on its ray is a tower. Left
multiplication preserves remoteness: by the right-suffix observation of
\apx{app:heads}, the ray of $fz$ retains the literal suffix $z$ until it
reaches $z$ or halts. The same observation shows that when $z$ is wide, any
term on the ray of $fz$ whose second child is a tower must already lie on the
ray of $z$.

For a wide term $x$, write $\Phi(x)$ if $xv$ is remote and satisfies $B(xv)$
for every wide $v$. Every dull term satisfies $\Phi$. Moreover, if
$f\hd\Sg T_h x$ and $\Phi(x)$ holds, then $\Phi(f)$ holds: in~\eqref{eq:tower}
at $fv$, the terms $q_1=xv$ and $q_2=v(xv)$ are dull and remote and satisfy
$B$ by~\eqref{eq:carry}, while $q_r$ is headless for all $r\ge 3$; hence $fv$
is remote, and splitting its edge over any wide base $y$ yields a lower
coefficient satisfying $B$ and a headless upper base $q_h y$. Since a wide
first child makes $f$ dull, $\Phi$ propagates backward along arbitrary rays.

The implication~\eqref{eq:carry} extends to every $x$ satisfying $\Phi(x)$: in
the first row of~\eqref{eq:edge}, $xy$ is dull with $B$ so every edge over
$xy$ succeeds; the second row uses $B(xy)$ and induction; the third uses
$B(x(ax))$ and headlessness of $x(ax)y$; and the fourth uses
$B((ax)(x(ax)))$ via~\eqref{eq:carry} for the dull argument $x(ax)$.
Furthermore, if $\Phi(x)$ holds and $cx$ is not remote, then $c\in\PP$: unary
$c$ already lies in $\PP$, and for $c\hd\Sg T_h b$, $h=1$ reduces to $bx$ by
restricted induction, $h=2,3$ produce remote second children starting with
$x(bx)$, and $h\ge 4$ yields a headless second child, while all remaining
cases are remote.

\begin{proof}[Proof of \lem{lem:subdiv}]
Allow both pair stops and return stops. Assume first that the base is remote.
Applying~\eqref{eq:escape} twice to a failing edge produces a failing edge
$(g,D)$ in which both entries are remote and $D$ is dull (after one step both
entries are remote, forcing the second child at the next step to be wide).
Applying~\eqref{eq:escape} to $(g,D)$ selects $t\hd\Sg ab$ on the ray of $g$
with $b$ wide; by~\eqref{eq:carry}, $a\in\PP$ and $T(D,bD)$ fails. Applying
\eqref{eq:escape} to $(D,bD)$ and~\eqref{eq:carry} first to the dull $bD$ and
then to $D$ yields $b\in\PP$. Hence $t$ is marked and $D$ cannot reach $g$
(otherwise $(t,D)$ would be a return stop), yet $(D,bD)$ is another failing
edge of the same kind with $bD\rays D$, a contradiction.

Next, for any base $x$ with $\Phi(x)$, a failure similarly yields $a\in\PP$
and $\neg T(x,bx)$. Since $bx$ cannot be remote, $b\in\PP$; moreover $bx$
satisfies $\Phi$ (by dullness if $b$ is wide and by backward propagation if
$b$ is a tall tower), so repeating at $(x,bx)$ contradicts $bx\rays x$ as
above.

For an arbitrary wide base $z$, a failing upper child $(xz,bz)$ must have a
tall tower $b$ (wide $b$ makes $bz$ dull, and $\Sg z$ is remote). A second
failure selects $t\hd\Sg ac$ on the ray of $xz$ with $c$ also a tall tower, so
$z\rays t$: wide $a$ would make $t$ dull and hence give $\Phi(z)$, $a=\Sg$
makes the new coefficient unary and stable, and a tall tower $a$ puts
$a,c\in\PP$ with $bz\rays z\rays t$, forming a return stop.

Finally, a failure over a tower $z$ must produce $(az,\Sg z)$, as all other
new bases are wide. For tall $z$, $az$ is low and cannot reach a head with
second child $\Sg$; for $z=\Sg$, one step produces a tall base. This completes
the proof of finite subdivision.
\end{proof}

\subsection{Side edges of recurrent terms}
In this subsection we allow only stable stops and pair stops. Say that $v$
\emph{finishes} if its ray reaches $\Sg$ or a unary head, and call $v$
\emph{internal} if it is cold and outside $\PP$. Every internal term is wide,
and every term whose ray reaches an internal term is itself internal. If $v$
is internal and $a\ne\Sg$, then $av$ is internal by~\eqref{eq:twoS} and
coldness. Moreover, if $u$ and $v$ are internal, then $uv$ never finishes:
inducting on a binary evaluation of $uv$ shows that its second child is again
a product of internal terms (a literal binary head would make $u$ unary; for
$u\hd\Sg ab$, $b$ is cold, so if $a=\Sg$ then $b\notin\PP$ and the next term
is $bv$, while otherwise induction applies to $(av)(bv)$). In particular, all
chains and all marked terms are internal.

Since~\eqref{eq:carry} still holds for $\Phi(x)$ under this stop selection, we
obtain two consequences:
\begin{enumerate}
\item If $\Phi(x)$ holds and $f$ never finishes, then $T(f,x)$ holds:
otherwise~\eqref{eq:escape} gives a second child $b$ that never finishes
(hence wide and outside $\PP$), and~\eqref{eq:carry} yields $B(bx)$, so the
dull base $bx$ admits every coefficient, a contradiction.
\item If $x$ is dull and never finishes, then $T(f,x)$ holds for every cold
$f$: in~\eqref{eq:escape} we must have $b\ne\Sg$, so $\Phi(bx)$ holds by
dullness or the tall-tower rule, and~\eqref{eq:carry} would contradict item~1
for $T(x,bx)$.
\end{enumerate}
Consequently, for internal $b,w$, every upper edge $(aw,bw)$ subdivides
without return stops. The same holds for every edge $(G_j z,Z_{p,q}z)$: if $z$
is wide its base is headless, while if $z$ is a tower its coefficient is cold
(by the low suffix for tall $z$ and the heads of $G_j\Sg$ for $z=\Sg$) and its
base is dull and never finishes (for $z=\Sg$ by the finite spine ending in
$\bot$ of \apx{app:trees}, and for tall $z$ because one jump yields a product
of internal terms, as $G_a z$ is low and outside $\PP$ by~\eqref{eq:twoS} and
$Z_{r,s}z$ is low and dull).

One further consequence will be needed below. Follow the right child at every
binary head and the sole child at every unary head; this extended right path
meets only finitely many unary nodes. By \lem{lem:forest} it suffices to
induct on presentations, since the special forms never finish and the other
cases reduce to their children. Hence
\begin{equation}\label{eq:no-unary}
                z\rays\Sg b \quad\Longrightarrow\quad z\not\B b ,
\end{equation}
because the unary count of $z$ strictly exceeds that of $b$.

\subsection{Comparing the stops}
\begin{proof}[Proof of \lem{lem:rowhalts}]
Allow either choice in a clock tie, and call a pair of edge lists
\emph{divergent} if it initiates an infinite run of the loop. A finite
refinement of either list preserves divergence: to verify this for a single
preliminary split, we commute it with the first loop move (splits after the
bottom edge commute immediately). For a split of the bottom edge, the original
move is either that same split, a split on the opposite side (which remains
available because the preliminary split lowers the clock), or a match of both
bottom edges (in which case the opposite edge can now split and both child
pairs match in order by $\mathcal B$). Formally, inducting on the well-founded
run tree of the refined lists proves well-foundedness before the split, since
every commuting move steps to a strict successor and a matched pair reduces to
the original tails.

In any divergent pair, both lists are nonempty and their bottom bases are
tree-equal. Indeed, prior to the first match only lower children are visited:
for two finite rays the sum of remaining lengths strictly decreases; for two
infinite rays both enter $\{Z_{m,n}\}$ and reach a common $Z_{0,j}$
by~\eqref{eq:z}, and the clock rule decreases the sum of distances to $Z_{0,j}$
until a match occurs (a side already at $Z_{0,j}$ has the smaller clock); and
mismatched ray types halt immediately. Thus a match must occur, verifying that
the initial bases are tree-equal.

By \lem{lem:subdiv}, refine both lists to the three leaf types, assigning
grade~$0$ to a stable edge, grades~$3,2,1$ to a pair edge whose base is a
tower, wide with a head, or headless, respectively, and grade~$4$ to a return
edge. Choose a divergent pair of leaf lists minimizing lexicographically the
combined counts of grades $4,3,2,1$ and then total list length.

Two stable bottom edges must match and cancel, shortening the lists. A pair
edge can face only another pair edge (by ray type), of the same grade (by base
tree equality); refining both along lower edges to a common literal pair and
cancelling it leaves upper edges $(G_j z,Z_{p,q}z)$ that refine to strictly
smaller grades: for a tower base $z$, the side-edge analysis uses pair stops
only at wide bases (since $Z_{p,q}z$ is wide and upward extensions stay wide);
for a wide headed $z$, the new base is headless so pair stops occur only at
that headless base; and for headless $z$, $T(cM,N)$ requires no pair stops.

Two return edges at the bottom match immediately, since their marked
coefficients occupy the unique marked position along tree-equal rays. For a
single return edge $(f,z)$ with $f\hd\Sg xy$, suppose $y$ takes $a$ ray steps
inside $\PP$ to reach a unary term $\Sg b$. Splitting $(f,z)$ once and
expanding the lower child yields the sequence of stable coefficients
\[
             \Sg b,\quad \underbrace{\Sg z,\ldots,\Sg z}_{a},
\]
where each copy after the first sits over a base whose ray reaches $z$. In the
upper child, following $xz\rays z\rays f$ produces the new return edge
$(f,yz)$ (since $yz\rays z$), while all side edges along this descent have
the form $(uw,vw)$ with $w=yz$ and $v,w$ internal (both reaching $f$), hence
refining strictly to grades below~$4$.

Against a stable edge on the opposite side, the first stable coefficient
$\Sg b$ must cancel. During the subsequent $a$ copies of $\Sg z$, the opposite
side cannot expose a return edge: expanding it as above would give a first
stable coefficient $\Sg b'$ with $b'\B b$ (as both bases have the same B\"ohm
tree and their rays end at corresponding unary nodes), so matching $\Sg z$
would force $z\B b$, contradicting~\eqref{eq:no-unary}. Pair edges are also
excluded by ray type, so the entire block consumes stable edges on the
opposite side. Repeating on the new return edge strictly shortens the opposite
list each time until either the comparison halts or two return edges cancel
(reducing the grade-$4$ count). Every case contradicts minimality.
\end{proof}

\section{Bounds on cuts}\label{app:bases}

We prove \propn{prop:finite}, working again in the conversion quotient
$\mathcal T/{\J}$.

\subsection{Heads over a heavy base}
Suppose first that $X$ is cold. If $\Sg c\le pX$ with $c>X$, cutting at $c$
yields $(dv)c\le pX$ with $X\le v<c$; since the coefficient $\Sg$ admits no
ray step, ray intersection forces $dv\rays\Sg$, contradicting coldness of $v$.
Hence $c\le X$.

For the remaining heavy bases, call a term \emph{protected} if it possesses a
dull cut (possibly itself). Protection is upward closed and implies width, as
every cut of a tower is a tower. Every heavy term whose ray reaches $\Sg$ is
protected: if all first children along that path were towers, the term would
be light, whereas a binary head with wide first child is dull.

Given a protected term $X$, let $K$ be the class generated by $X$, all
products $pX$, and all products $AB$ where $B\in K$ and either $A\in K$ or $A$
is protected with $A\le X$. Every element of $K$ is protected and satisfies
$\ge X$. Whenever a permitted left operand $A$ has head $\Sg c$ or
$\Sg T_h c$, we have $c\le X$ and $c$ is protected: for $A\le X$ this follows
from adjacency and readiness of $A$, while for $A=pX$ such a head forces $p$
to be a tower by~\eqref{eq:wide}, giving $c=X$; all other products in $K$ are
dull.

Every allowed move~\eqref{eq:allowed} from $K$ stays inside
$K\cup\downarrow X$. For $pX$, a unary $p$ yields second child $X$ (and any
allowed first child lies below $X$), while $p=\Sg T_h b$ starts the
recurrence~\eqref{eq:tower} inside $K$ and remains there. For $AB$, a unary
$A$ yields second child $B\in K$ and first child at most $X$, whereas
$A=\Sg T_h c$ gives $cB\in K$ by the observation above so the recurrence
again stays in $K$. This establishes the first implication of~\eqref{eq:heavy}.

For the second implication, suppose $\Sg ab\le pX$ with $X<b$. Cutting at $b$
gives $(dv)b\le pX$ with $X\le v<b$; intersecting rays with the stable
coefficient $\Sg a$ yields $dv\rays\Sg a$, and applying the first implication
to the heavy base $v$ gives $a\le v<b$.

\subsection{Counting unary cuts}
Apply \lem{lem:subdiv} to the initial right spine of $T$. Each stable edge
introduces at most one cut. The base of a return edge reaches a marked term
whose ray terminates at a unary head, so that base is cold; by the cold case
above, the only possible new unary cut lies immediately above the base.

For a pair edge $(Z_{m,n},r)$, repeatedly taking the lower child yields a
strictly decreasing sequence of cuts $Z^{(j)}r$ bounded below by $r$, where
$Z^{(j)}$ evolves along~\eqref{eq:z}; exposing any cut in $(r,Z_{m,n}r]$ via
a finite refinement shows that it lies at or above some $Z^{(j)}r$. Each
$Z^{(j)}r$ is cold because its downward chain is infinite. Every intervening
upper edge has coefficient $G_s r$, which is also cold: if $r$ is cold this is
immediate, and if $r\rays\Sg$ then $\Sg(T_2 r)\le r(T_2 r)$ makes
$G_0 r=\Sg(T_2 r)(r(T_2 r))$ cold, with $G_{s+1}r=\Sg r(G_s r)$ completing the
induction. A new unary cut on such an upper edge would have to sit immediately
above its cold base, forcing $G_s r\rays\Sg$, which is impossible. Thus $u(T)$
is finite.

\subsection{An obstruction at adjacent cuts}
Let $r$ be wide and $w$ be wide and dull, and assume that either $r$ is dull
or $b$ is a tower. We claim that
\begin{equation}\label{eq:adjacent}
            (br)w\quad\text{and}\quad ((\Sg b)r)w
                \quad\text{have no common upper bound}.
\end{equation}
First observe that under these hypotheses, $br\rays r$ implies $b\in\PP$ (with
$\PP$ read modulo conversion). For a tower $b$, only $b=\Sg$ needs checking,
and $\Sg r$ has no ray step. For dull $r$, a unary $b$ lies in $\PP$ directly,
and otherwise readiness gives $b=\Sg T_h c$: if $h\ge 2$ then
$r<r(cr)\le q_h$ with $r(cr)$ headless, so the ray cannot reach $r$; if $h=1$,
one step reaches $cr$ and induction on the shorter ray applies.

If $(br)w$ and $((\Sg b)r)w$ had a common upper bound, the rays of $br$ and
$(\Sg b)r$ would have to meet. Because $b<\Sg b$ and $\Sg b$ has no ray step,
these two products share no cut strictly above $r$, forcing $br\rays r$ and
hence $b=T_2^k(\Sg c)$ for some $c$ and $k\ge 0$ (where $T_2^k$ denotes $k$
iterated left multiplications by $T_2$). Then
\[
  (cw)(rw)=(\Sg cr)w\le(br)w,\qquad
  ((\Sg c)w)(rw)\le(bw)(rw)=((\Sg b)r)w ,
\]
yielding another counterexample $(c,w,rw)$ with $w$ and $rw$ wide and dull
while strictly decreasing the count of unary nodes along the extended right
path of \apx{app:rows} from $b$ to $c$. This proves~\eqref{eq:adjacent}.

\subsection{Bases that can reach or cross a cut}
For any $z\in\A(Y)$, fix $h$ with $Y\le hz$. At every intermediate cut
$z<w<Y$, exposing $w$ via a split yields
\begin{equation}\label{eq:cross}
             z\le v<w,\qquad (av)w\le hz ,
\end{equation}
so for every $pw\le Y$ the rays of $av$ and $p$ meet. Subdividing the spine of
$Y$ via \lem{lem:subdiv}, we discard open intervals while retaining only
finitely many candidate endpoints for $z$.

For a pair edge $(Z_{m,n},r)$, write $Z_{m,n}=\Sg G_s Z_{p,q}$ and
$w=Z_{p,q}r$, so $(G_s r)w\le Y$. Suppose $r<z<w$. By the lower-edge argument
above, infinitely many cuts lie strictly between $r$ and $z$, so the finite
ray from $av$ in~\eqref{eq:cross} cannot descend to or below $r$; its meeting
point with the ray of $G_s r$ therefore lies strictly above $r$. Taking the
lesser of this meeting point and $v$ (both comparable below $av$) gives a
common cut of $G_s r$ and $Z_{p,q}r$ strictly above $r$, forcing the finite
ray of $G_s$ to meet the infinite ray of $Z_{p,q}$, a contradiction. Hence the
open lower interval $(r,w)$ may be discarded, while the upper edge subdivides
into stable edges and pair edges of strictly lower grade (\apx{app:rows}).

For a return edge $(f,v_0)$ with $f=\Sg xy$, $x,y\in\PP$, $v_0\rays f$, write
$y=T_2^k(\Sg b)$ and set $v_{a+1}=y v_a$, $r=v_2$, and $w=v_0 r$. Applying
$v_0\rays f$, $v_1\rays (\Sg b)v_0$, $xv_1\rays v_1$, and $xv_0\rays v_0\rays f$
in turn yields
\[
       r<fr\le w<(br)w\le v_1 r\le fv_1\le fv_0\le Y .
\]
If $r<z<fr$, adjacency gives $(\Sg b)r\le z$ (since $(\Sg b)r\le yr\le fr$).
Apply~\eqref{eq:cross} at $w$. If the rays of $av$ and $br$ met strictly above
$r$, taking the minimum with $(\Sg b)r$ would give a common cut of $br$ and
$(\Sg b)r$ strictly above $r$, impossible as above. Otherwise the ray of $av$
passes through $(\Sg b)r$, whence
\[
             ((\Sg b)r)w\le(av)w\le hz,\qquad (br)w\le Y\le hz .
\]
Every $v_a$ is wide (as $f\le v_a$ has a binary head), so $w$ is wide and dull;
moreover, if $b$ is wide then $y$ is wide and $r$ is dull. Thus~\eqref{eq:adjacent}
applies in every case, allowing us to discard the interior of the return edge
after two turns, whose side edges require only stable and pair stops.

By induction on edge grade, the remaining subdivision is finite and contains
every $z\in\A(Y)$ among its endpoints. This proves finiteness of $\A(Y)$ and
completes \propn{prop:finite}.

\section{Construction and coverage of the filtration}\label{app:coverage}

\subsection{The successor rule}
Set $D_0=\{\Sg\}$ and $D_\omega=\bigcup_{n<\omega}D_n$. At each successor
stage $r=s+1$, given a set $B\subseteq D_s$ of extra coefficients, define
$D_r$ inductively by three clauses:
\begin{enumerate}
\item include all of $D_s$;
\item for every light $z\in D_r$ and $f\in D_s$, include $fz$ whenever $f$ has
no binary head or $f\in B$;
\item for every starting edge $(f,X)$ at stage $r$ with $X,f\in D_r$, include
all of $\M_X(f)$.
\end{enumerate}
In clause~3, the starting-edge condition is that of \sect{sec:origins}: $X$ is
heavy, and either $f\in D_s$ or $f\in\Lambda(X)$ satisfies~\eqref{eq:unary}.
Because every reference to $D_r$ in the premises is positive, membership in
$D_r$ is inductively well defined. We require every $F\in B$ to be either
headless or of the form $\Sg ab$ with $b\in B$ satisfying
\begin{equation}\label{eq:extras}
 z\in D_r\cap\LL\quad\Longrightarrow\quad
            (az,bz)\text{ is a starting edge at }r .
\end{equation}
Only stages $\omega+1$ and $\omega+2$ will use a nonempty set $B$.

Assume inductively that stage $s$ is downward closed, closed under taking head
children, and supplies paths from $\Sg$ whose coefficients and upper endpoints
remain in $D_s$ under arbitrary refinement. Inducting on the three clauses
supplies paths to all elements of $D_r$ (reusing a stage-$s$ path, appending a
light-base edge, or appending the path of \lem{lem:origin}, respectively),
preserving these three edge origins under refinement: for an extra edge, its
lower child is another extra edge while its upper child is a starting edge
by~\eqref{eq:extras}. Every upper endpoint belongs to $D_r$ by the clauses
themselves, so exposing any cut establishes downward closure of $D_r$. It
remains to verify membership of history coefficients and~\eqref{eq:unordered}.

\subsection{Control of both operands}
Write $I(T)$ for the condition that~\eqref{eq:unordered} holds at every
unordered binary head $\Sg ab\le T$. Clearly $I$ passes downward to cuts and
holds on $D_s$ by closure of $D_s$. Observe that whenever $X$ is heavy, $I(X)$
holds, $f\in D_r$, and~\eqref{eq:unary} holds for $(f,X)$, we have $I(fX)$:
for any unordered $\Sg ab\le fX$ not already below $X$, adjacency
and~\eqref{eq:heavy} force $b=X$, so the coefficient just above $X$ gives
$f\rays\Sg a$, and~\eqref{eq:unary} applies since $a\not\le X$ and $a\le f$.
This new-head argument requires no information about heads at or below $X$.

We now prove $I(T)$ by induction on the derivation of $T\in D_r$. At a
light-base edge $(f,z)$, any new unordered head immediately above $z$ has
small first child because $f\in D_s$ reaches the corresponding unary
coefficient. An unordered head with second child strictly above $z$ requires an
extra edge: refining to expose that head and following lower edges until the
first upper edge containing it (which terminates because the second child lies
strictly above $z$) reaches a starting edge over a heavy base
by~\eqref{eq:extras}, where the new-head argument applies (since every
starting coefficient satisfies~\eqref{eq:unary}, including small ones).

For clause~3, starting from $I(X)$ and $I(f)$, we maintain three invariants
along a history for its current coefficient $p$ and base $V$:
\begin{enumerate}
\item $p,V\in D_r$, both satisfy $I$, and $V$ is heavy;
\item $(p,V)$ satisfies~\eqref{eq:unary};
\item for every unordered $\Sg ab\preccurlyeq p$, either $a,b$ are both small
or $b\in\Lambda(V)$.
\end{enumerate}
These hold initially by the starting-edge condition (small terms have small
head children at every cut, and $\Lambda(X)$ is downward closed) and are
preserved when passing from $p$ to any $q\preccurlyeq p$, with every $qV$
lying in $\M_X(f)$ and satisfying $I$ by the new-head argument.

At a choice $\Sg ab\preccurlyeq p$, the next base $bV$ is one such product.
If $a\le b$, so is $aV$. If $a\not\le b$, then either $a$ is small, or else
item~3 and $I(p)$ make $a\in\Q\cap D_r\cap\Lambda(b)$ cold with
$b\in\Lambda(V)$, in which case \lem{lem:lambda} gives $a\in\Lambda(V)$ and
\eqref{eq:unary} holds vacuously for $a$. Thus $(a,V)$ is a starting edge in
either unordered case, giving $aV\in D_r$ and $I(aV)$ by the new-head
argument. For the next coefficient $aV$,~\eqref{eq:heavy} ensures that every
$\Sg c\preccurlyeq aV$ satisfies $c\le V$ and every unordered
$\Sg de\preccurlyeq aV$ satisfies $e\le V$, preserving all three invariants at
$(aV,bV)$. Consequently every element of $\M_X(f)$ and every history
coefficient lies in $D_r$ and satisfies $I$.

This proves all path, history, and unordered-head properties at stage $r$.
Closure under head children follows from downward closure for unary, second,
and ordered first children, and from $I$ for unordered first children. Stage
$0$ is trivial and closure passes to the union $D_\omega$, proving all
stage-level claims of \propn{prop:rank} subject to verifying~\eqref{eq:extras}.

\subsection{The two extra sets}
The limit stage $D_\omega$ contains every normal form (by syntax, since every
application in a normal form has a stable coefficient) and is closed under
application whenever the right operand is heavy or the left operand is stable;
in particular, all towers, chains, and light terms lie in $D_\omega$.

Whenever $t$ and $z$ are light, $tz$ is cold and lies in $D_\omega$: coldness
follows from $\Sg z\le tz$ (as $t\rays\Sg$), and for $t=\Sg T_h b$ writing
$tz=(T_h z)(bz)$ gives $tz\in D_\omega$ by induction on $t$ (with $T_h z$
normal and $bz$ cold). The same holds for $az$ whenever $a$ is a chain and $z$
is light: for an initial chain $a=\Sg T_h T_d$, putting $w=T_d z\in\LL$ yields
\[
             az=(T_h z)w=(T_{h-1}w)(zw),
\]
whose right operand $zw$ is cold by the light case, and the chain induction
step is identical.

We next give a sufficient condition for~\eqref{eq:extras} at stages
$s\ge\omega$. Writing $\mathcal K$ for the set of chains, suppose every
$F\in B$ is dull and small, and every headed $F\in B$ has the form
\begin{equation}\label{eq:pool}
 F=\Sg ab,\qquad a\le b,\quad b\in B,\qquad
 a\in\mathcal K\cup B\quad\text{or}\quad
 a=T_d U\ (d\ge 2,\ U\in B).
\end{equation}
Following the second child shows that every $F\in B$ is cold, and for every
light $z$, every cut in $(z,Fz]$ is cold: if the ray of $F$ stops, its final
headless coefficient gives a headless product immediately above $z$, whereas
if it is infinite, every cut bounds $F'z$ for some ray descendant $F'$ and
hence has infinitely many cuts below it.

We claim that $Fz$ is dull and belongs to $\Q$. For wide $z$, $Fz$ is
headless. For $z=\Sg$, the readiness test of \apx{app:heads} shows that for
any cold wide $p$, $p\Sg$ is ready if and only if $p=T_2 c$ in the quotient.
Thus $F\Sg$ is dull; if it has a head, writing $F=\Sg ab$ makes $b\Sg$ wide
and forces $a\Sg$ to be ready. Since $a$ is wide and cold by~\eqref{eq:pool},
we obtain $a=T_2 c$ with $c\in\mathcal K\cup B$ and
\[
            F\Sg=\Sg(b\Sg)((c\Sg)(b\Sg)).
\]
Similarly, any head of $(c\Sg)(b\Sg)$ with $c\in\mathcal K\cup B$ forces
$c=T_2 t$ with $t\in\mathcal K\cup B$ and produces the same ordered binary
head shape with $t$ in place of $c$. Inducting on the length of an allowed
path shows that it meets only ordered binary heads or headless terms, proving
$Fz\in\Q$.

We now verify that $(az,bz)$ is a starting edge at $r$. Its heavy base $bz$
lies in $D_r$ by clause~2. If $a\in\mathcal K$, then $az$ is small by the
chain calculation above. If $a\in B$, then $az\in D_r$ by clause~2,
$az\in\Lambda(bz)$ by $a\le b$ and coldness on $(z,az]$, and~\eqref{eq:unary}
holds vacuously since $az\in\Q$.

Finally, if $a=T_d U$ ($d\ge 2, U\in B$), put $u=Uz$. Then
$az=(T_{d-1}z)u\in D_r$ via the small coefficient $T_{d-1}z$ over the heavy
base $u$, and both $u$ and $az$ lie in $\Lambda(bz)$ because $U\le a\le b$ and
$(z,az]$ is cold. It remains to check that $\Sg c\preccurlyeq az$ implies
either $c=u$ or $c\in D_s$. The children of $az$ arise from the recurrence
starting with $z\in D_s$ and $u$ (which is dull and in $\Q$). For any light
term $t$, the only unary head reachable by allowed moves from $tu$ is $\Sg u$:
inducting on $t$, $t=\Sg$ is immediate, while for $t=\Sg T_h v$ the recurrence
starts with $u,vu$, followed by the headless $u(vu)$, then $\Sg u(u(vu))$ (for
$v=\Sg$) or a headless term (otherwise), and solely headless terms thereafter.
Returning to the recurrence starting with $z,u$, its third term is $zu$, its
fourth is headless, its fifth is either headless or has children $u$ and a
headless term, and all later terms are headless. This verifies~\eqref{eq:unary}
and hence~\eqref{eq:extras}.

At $s=\omega$, let $B_1$ be generated by all headless elements of $D_\omega$
together with the rule
\[
    pq\in B_1\quad\text{if}\quad
    p\in\mathcal K\ \text{or}\ p=T_d U\ (d\ge 2,\ U\in B_1),
    \qquad q\in\mathcal K\cup B_1 .
\]
All elements of $B_1$ are dull and belong to $D_\omega$ (as both factors are
wide and $q$ is cold). Writing $p=\Sg T_h c$ (either $c$ tall with $h\ge 2$,
or $c\in\mathcal K\cup B_1$) and running~\eqref{eq:tower} from $q_0=q,q_1=cq$,
the children $q_{h-1},q_h$ are ordered: $q_1$ is a chain, a term $T_d U$
($U\in B_1$), a member of $B_1$, or headless in $D_\omega$; $q_2=q q_1$ and
$q_3=q_1 q_2$ belong to $B_1$ (by dullness or the rule); all later terms are
headless; and all lie in $D_\omega$ by coldness of their right factors (with
$q_h\in B_1$ even at $h=1$, where $c$ is not a tower). Thus $B_1$
satisfies~\eqref{eq:pool}, so stage $\omega+1$ adds every chain product
applied to a light argument, in particular every $P_{m,n}=Z_{m,n}\Sg$.

At $s=\omega+1$, for each pair $Z_{m,n}=\Sg G_l Z_{p,q}$ set $P'=P_{p,q}$ and
$t_a=(G_a\Sg)P'$ ($0\le a\le l$), so $t_l=P_{m,n}$, $t_0$ is headless, and
$t_{a+1}=\Sg P' t_a$. Collecting all such $t_a$ into $B_2$ gives dull terms
that are small at $\omega+2$ (by downward closure) and satisfy $P'\le t_a$,
again satisfying~\eqref{eq:pool}. Stage $\omega+2$ therefore adds every
$P_{m,n}$ applied to a light argument. At every other successor stage we set
$B=\varnothing$.

\subsection{Closure under arbitrary application}
Put $D=\bigcup_{r<\omega+\omega}D_r$; like $D_\omega$, $D$ is closed under
application whenever the right operand is heavy or the left operand is stable.
Set $\LL_+=\LL\setminus\{\Sg\}$ (every member of $\LL_+$ is wide). For wide
$U$, write $P(U)$ if $U\in D$ and $Uy$ is heavy and belongs to $D$ for every
$y\in\LL_+$. Let $\mathcal V$ consist of all terms of the three kinds
\[
 \LL_+,\qquad \Sg U\text{ with }P(U),\qquad
                   \text{dull }U\text{ with }P(U).
\]
Every member of $\mathcal V$ satisfies $P$ (by the light-product calculation
for $\LL_+$, and because $\Sg Uy$ has wide first child and is thus heavy).

We claim that $\mathcal V$ is closed under binary application. Given
$A,B\in\mathcal V$, the product $AB$ lies in $D$ (by $P(A)$ if $B$ is light,
and by heavy right-operand closure otherwise) and is dull. To establish
$P(AB)$, it suffices to show $ABy\in D$ for every $y\in\LL_+$, as $ABy$ is
headless. When $A$ is dull, $AB$ is headless; when $A=\Sg U$,
$ABy=(Uy)(By)\in D$ since $By$ is heavy. For $A=\Sg T_h b\in\LL_+$ and $B$ of
the second or third kind, we induct on the light construction of $A$: in the
recurrence $p_0=B,p_1=bB,p_{m+2}=p_m p_{m+1}$, $p_1$ has the second kind if
$b=\Sg$ and the third kind otherwise (by induction), so the cases already
proved place every $p_m$ ($m\ge 2$) in the third kind, yielding
$ABy=(p_{h-1}y)(p_h y)\in D$. When $B\in\LL_+$, repeating the induction uses
the preceding case on $p_2=Bp_1$ and proceeds identically. Thus $\mathcal V$
is closed under application.

Finally, we show by induction on a presentation $f\in D$ (\lem{lem:forest})
that $fz,fzy\in D$ for all $z,y\in\LL_+$. Every head child of $f$ lies in $D$
by closure. For $\Sg$ and headless $f$, the stable-coefficient rule applies;
for chain products and $P_{m,n}$, stages $\omega+1$ and $\omega+2$ give
$fz\in D$, which is headless because $f$ is dull; for $f=\Sg a$, stability
gives $fz\in D$ and $fzy=(ay)(zy)\in D$ with $zy$ cold. For $f=\Sg ab$, write
$fz=(az)(bz)$: if $bz$ is heavy then closure applies, and if $bz$ is light
then $bz\in\LL_+$ so the two-argument induction hypothesis for $a$ yields
$fz\in D$. For $fzy$, wide $a$ makes $fz$ headless, whereas $a=T_h$ starts
the recurrence with $z,bz\in\mathcal V$ ($bz$ has the second kind if $b=\Sg$,
the first if $b$ is tall, and the third if $b$ is wide by induction on $b$),
giving $fzy=(q_{h-1}y)(q_h y)\in D$. One last induction on presentations
establishes $f\Sg\in D$ (the only nontrivial case is $f=\Sg ab$, where
$a\Sg,b\Sg\in D$: if $b\Sg$ is light then $b\Sg\in\LL_+$ and the previous
result applies to $a\Sg$, while otherwise heavy closure suffices). Therefore
$D$ contains $\Sg$ and is closed under application, proving coverage and
completing \propn{prop:rank}.

\section{Positive answers and the least common reduct}\label{app:witness}

\subsection{Existence}
Recall that $|t|$ denotes the leaf count of a literal term $t\in\mathcal T$.
Reduction is antisymmetric on $\mathcal T$: each contraction~\eqref{eq:rule}
changes the leaf count by $|z|-1$, which is strictly positive when $|z|>1$;
when $z=\Sg$, $|t|$ is unchanged while the sum of $|p|$ over all subterms of
the form $p\Sg$ (counted with multiplicity) strictly decreases, since the root
loses $1+|x|+|y|$ while the two new applications contribute $|x|+|y|$, inner
and exterior contributions stay fixed, and any further contributions along the
old spine can only be lost.

For any reduction $fz\red t$, either $t=f'z'$ via componentwise reductions
$f\red f'$ and $z\red z'$, or else the deterministic root jump from $fz$
exists and its result reduces to $t$: stopping immediately before the first
root contraction, the backward head lemma (\apx{app:heads}) gives
$f\hd\Sg xy$ with $x,y$ reducing to the exposed head children, so performing
the jump first and replaying the argument reductions in both copies of $z$
reaches $t$.

\begin{lemma}\label{lem:least}
Every convertible pair $a\J b$ admits a unique least common reduct $K(a,b)$.
Whenever $f\J g$ and $z\J w$, we have
\begin{equation}\label{eq:least}
            K(fz,gw)=K(f,g)\,K(z,w).
\end{equation}
\end{lemma}
\begin{proof}
We first prove by induction on $N\ge 0$ that for any two terms, among all
their common reducts of leaf count at most $N$ (if any exist), there is a
least one. The case $N=0$ is vacuous; assume the claim holds at $N-1$.

We begin with a factorization lemma for $f\J g$ and $z\J w$: given any common
reduct $t$ of $fz$ and $gw$ with $|t|\le N$, there exist common reducts $F$ of
$f,g$ and $Z$ of $z,w$ such that $FZ\red t$. Induct lexicographically on
$(|t|,|t|-|z|)$. If one side reduces to $t$ with its root fixed, the opposite
side must also keep its root fixed (a root jump on the opposite side would
place a proper extension of the same cut at the right child of $t$,
contradicting \lem{lem:cuts}), in which case the two immediate subterms of $t$
suffice. Otherwise both sides perform root jumps to $(xz)(yz)$ and
$(x'w)(y'w)$, whose corresponding head children are convertible by confluence.
Since $|yz|>|z|$ lowers the second induction entry, factorization applies to
$(xz)(yz)$ and $(x'w)(y'w)$, yielding common reducts $M$ of $xz,x'w$ and $O$
of $yz,y'w$ with $MO\red t$. Both $M$ and $O$ are strictly smaller than $t$,
so applying factorization again to each gives
\[
             XZ_1\red M,\qquad YZ_2\red O ,
\]
where $X,Y$ are common reducts of the head children and $Z_1,Z_2$ are common
reducts of $z,w$ of leaf count at most $N-1$. Choosing their bounded least
common predecessor $Z$ by the induction hypothesis at $N-1$ gives
$(\Sg XY)Z\to(XZ)(YZ)\red MO\red t$, proving factorization.

Now consider arbitrary terms $a,b$ admitting a common reduct of leaf count at
most $N$. The case where either term is $\Sg$ is immediate, so write $a=fz$
and $b=gw$. If each side can keep its root fixed on a path to some common
reduct (possibly different targets on the two sides), then $w\le z$ and
$z\le w$ in the quotient, giving $z\J w$; keeping one root fixed then forces
both roots to stay fixed at that target, giving $f\J g$. By factorization, the
product of the two bounded least common reducts at $N-1$ reduces to every
common reduct of size at most $N$, and therefore itself has size at most $N$.
If instead one side must perform a root jump to reach every common reduct,
performing that deterministic jump preserves all common targets while strictly
decreasing $(|t|-|z|)+(|t|-|w|)$ for any fixed common target $t$. This
completes the induction on $N$.

Finally, for any fixed common reduct $t$ of $a$ and $b$, the bounded least
common reduct at size $|t|$ remains least at every larger bound $N\ge |t|$
(since the bounded least at $N$ reduces to $t$ and therefore has size at most
$|t|$). Antisymmetry of reduction yields uniqueness, and factorization yields
\eqref{eq:least}.
\end{proof}

\subsection{Keeping the final copy of a base}
Given a reduction $a\red t$, call a term $v$ \emph{retained} if $t=C[x]$ for a
context $C[\cdot]$ built purely from left multiplications, with $v\red x$ and
$a\red C[v]$. Every literal right suffix $v$ of $a$ is retained: tracking its
occurrence by induction on the reduction length, any step inside the
occurrence can be postponed and any disjoint step can be copied, while at a
contraction duplicating the argument containing the occurrence we contract
using the postponed version, replay all postponed steps inside the left copy,
and continue tracking the right copy. Applying the same observation inside
$v\red x$ shows that every literal right suffix of a retained term is again
retained.

Suppose $t=K(a,b)$, and let $v$ and $w$ be retained on the two sides with
$v\J w$. Their copies occupy the same right-spine position in $t$, because
convertible right suffixes of a single term coincide by \lem{lem:cuts}.
Replacing that copy by $K(v,w)$ produces a common reduct of $a$ and $b$ (by
retention) that reduces to $t$ (by leastness of $K(v,w)$), so it equals $t$ by
antisymmetry. In particular, $K(v,w)$ occurs literally along the right spine
of $t$.

\subsection{The successive cuts}
Assume $a\J b$. By \thm{thm:intersection},~\eqref{eq:fixed}, and
\lem{lem:tests}, $\Row(a,b)$ returns a list of pairs $(f_i,g_i)$ with
$f_i\J g_i$, maintaining convertible bases at every step. We maintain the
invariant that every pending edge on either side has its upper endpoint
retained in $t=K(a,b)$, which holds initially.

Whenever the loop splits $(f,z)$ against $(g,w)$, consider the retained
occurrences of $fz$ and $gw$ in $t$. If $fz$ could reduce to its occurrence in
$t$ with its root fixed, the coefficient immediately above the cut of $z$ in
$t$ would be a reduct of $f$, while also being convertible to a ray descendant
of $g$ (taking the bottom edge in the refinement from $gw$), contradicting the
clock rule of \sect{sec:row}. Thus the occurrence of $fz$ in $t$ is reached
after the deterministic root jump, so the jumped term $(xz)(yz)$ is retained
(replacing $fz$ inside the witnessing context), as is its right child $yz$;
these are precisely the two new upper endpoints.

When the loop records $(f_i,z)$ against $(g_i,w)$, their upper endpoints are
convertible, so their least common reduct occurs literally on the spine of $t$
and equals $K(f_i,g_i)\,K(z,w)$ by~\eqref{eq:least}. Since the base cut is the
preceding matched cut (initially $\Sg$), uniqueness of cut positions in $t$
forces the successive literal suffixes of $t$ to be
\[
         v_0=\Sg,\qquad v_i=K(f_i,g_i)\,v_{i-1},
\]
terminating at $v_m=t$.

Conversely, if every coefficient pair $(f_i,g_i)$ is convertible, multiplying
along the matching refined lists from $\Sg$ gives convertible endpoints by
congruence and~\eqref{eq:split}; hence every $\yes$ answer of $\Test_n$ has
convertible inputs by induction on $n$, and the spine formula above identifies
its witness with $K(a,b)$. Because each $K(f_i,g_i)$ has strictly smaller left
depth $d_L$ than $t$, induction on $d_L(t)$ (starting from literal identity
and $t=\Sg$) establishes \propn{prop:positive}.

\end{document}